\pdfoutput=1
\documentclass[11pt]{article}
\usepackage[a4paper,left=3cm,right=3cm,top=3.5cm,bottom=3.5cm]{geometry}
\usepackage{amsmath,amsthm,amsfonts,mathrsfs,enumerate,bbm}
\usepackage[T1]{fontenc}
\usepackage{mlmodern}
\usepackage{authblk}
\usepackage{natbib}
\usepackage{multirow}
\usepackage{booktabs,float,graphicx}
\usepackage{comment}
\setcitestyle{authoryear,round}
\usepackage[svgnames]{xcolor}
\usepackage{hyperref}
\hypersetup{unicode=true,bookmarksnumbered=true,bookmarksopen=true,colorlinks=true,linkcolor=RoyalBlue,citecolor=RoyalBlue,urlcolor=RoyalBlue}
\usepackage{indentfirst,setspace}
\newtheorem{theorem}{Theorem}

\newtheorem{lemma}{Lemma}
\allowdisplaybreaks[4]
\title{Semiparametric Transfer Learning for Competing Risks under Label Shift}

\author{Li Jin}
\author{Wen Yu}
\author{Ming Zheng}
\affil{Department of Statistics and Data Science, School of Management, Fudan University, Shanghai, China}

\date{}
\begin{document}
\maketitle

\begin{abstract}

Predicting cause-specific cumulative incidence for newly diagnosed patients plays a central role in prognostic assessment in competing risks. However, shifts in patient populations and clinical practice may change the joint distribution of event time and cause relative to historical cohorts, leading models fitted on source data to yield biased target predictions. We study this problem under label shift, where the event time-cause distribution may differ between source and target populations while the covariate distribution conditional on event time and cause stays invariant. We propose a semiparametric transfer learning framework that models the target cumulative incidence functions through a semiparametric transformation model and leaves the source distribution unspecified, extending the existing parametric approach for a single survival endpoint under label shift to competing risks. A sieve likelihood based training procedure using right-censored source data and target covariates only is developed to estimate the model, requiring no target outcomes and thus remaining applicable under follow-up delays. We establish asymptotic properties of the proposed estimators. Simulations assess finite-sample performance on inference and prediction, and an application to SEER breast cancer data shows improved prediction of breast cancer death and other-cause death among older women.

\vspace{1.5em}\noindent{\bf Keywords:} Transfer learning; Right censoring; Survival prediction; Cumulative incidence; Transformation models

\vspace{3em}

\end{abstract}

\section{Introduction}\label{sec:intro}
In time-to-event studies with mutually exclusive competing events \citep{Geskus2024}, the cause-specific cumulative incidence function (CIF) is of direct clinical interest for evaluating patient prognosis, as it quantifies the probability of occurrence of a given event at a specific time \citep{latouche2013competing}. Precise prediction of these probabilities for newly diagnosed cohorts based on historical records is crucial for clinical risk assessment. In many real applications, follow-up delays leave the event time outcomes unobserved for the target cohort of interest, making prediction reliant on historical source data. However, shifts in patient populations and clinical practice often introduce changes to the mortality risks of the target cohort compared with historical source ones  \citep{Caswell2024,Taylor2023}. Thus, models fitted to source data may yield biased predictions for the target population. 

\begin{figure}[tbp]
\centering
\includegraphics[width=0.9\textwidth]{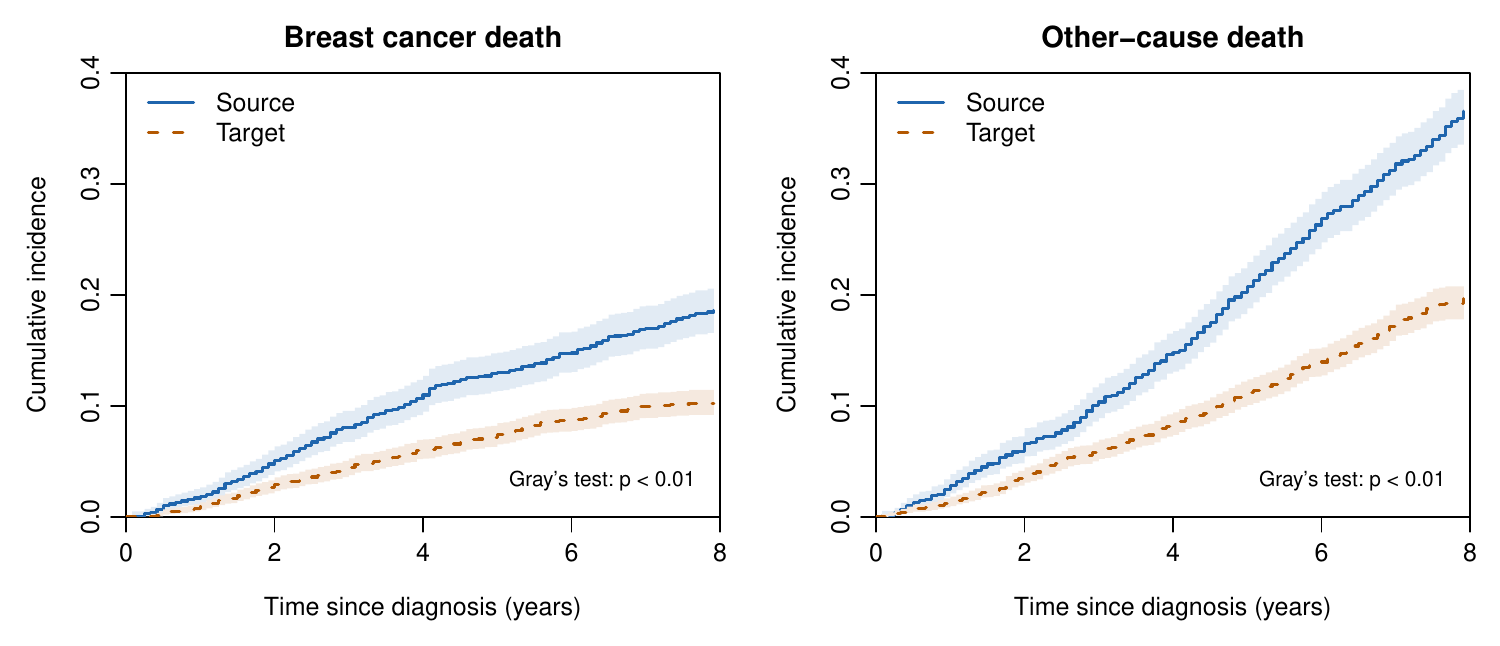}
\caption{Aalen-Johansen estimates of the cumulative incidence of breast cancer death and other-cause death in the source and target populations.}
\label{fig:real-aj}
\end{figure}

A practical example arises in the breast cancer data from the Surveillance, Epidemiology, and End Results (SEER) program. Accounting for both breast cancer death and other-cause death is particularly important for the prognostic assessment and treatment planning for older women \citep{Biganzoli2021}. We consider the data from women aged 65 years or older, with diagnosis in 2010 and 2015 as the source and target data, respectively. The Aalen-Johansen estimates \citep{AalenJohansen1978} in Figure~\ref{fig:real-aj} show lower cumulative incidence for both causes in the target data relative to the source, with the Gray's test \citep{Gray1988} yielding $p<0.01$ for each cause. These marginal differences in mortality risks lead to the phenomenon of label shift, under which the distribution of event time and cause differs between target and source populations, while the conditional distribution of covariates given event time and cause remains invariant. Section~\ref{sec:real_data} further examines the conditional distribution assumption separately for each covariate among observed deaths. The statistical challenge is to predict the target CIFs based on the source data and the target covariates, without observing the target outcomes. 

Standard competing risks methods estimate CIFs from follow-up data within a single population through the cause-specific hazard models or direct regression. The commonly used approaches include the proportional hazards (PH) subdistribution model \citep{FineGray1999} and the proportional odds (PO) model \citep{Eriksson2015}. For joint CIF modeling, \citet{MaoLin2017} accommodates PH and PO links within semiparametric transformation models, allowing different links across causes. A nonparametric alternative is provided by the competing risks random forests of \citet{Ishwaran2014}. More recently, \citet{wu2026analysis} extends Fine-Gray regression to accommodate covariates censored by detection limits, and \citet{tanaka2026estimating} introduces a polytomous regression approach that models all causes jointly and enforces coherence. These methods, however, do not address the CIF estimation problem directly when there exist distribution shifts between source and target populations. 

To deal with distribution shift problems, various transfer learning approaches have been developed. For transfer learning of survival data, \citet{Li2023} develops an adaptive information borrowing approach under Cox models that allows differences in regression coefficients and baseline hazards across populations. \citet{Lu2026} designs weights to accommodate covariate distribution and coefficient shifts. When only target covariates are available, \citet{Steingrimsson2023} evaluates target prediction performance under the covariate shift assumption, which assumes the covariate distributions of the target and source population to be different, but the conditional event-time distributions given covariates are the same.

The label shift assumption, on the contrary, assumes the marginal distribution of event-time and cause to be different for the target and source populations, with the conditional distribution of covariates given event-time and cause being the same. Early work on label shift mainly focuses on classification, adjusting the predictions for changes in class proportions across populations \citep{Saerens2002,LiptonWangSmola2018}. For label shift with continuous outcomes, \citet{Kim2024a} propose a nonparametric regularized approach to estimate the importance weight function from an ill-posed integral equation. \citet{LeeMaZhao2025} develop doubly flexible estimation for target population parameters, accommodating both discrete and continuous outcomes.
For time-to-event data with right censoring, \citet{Zong2026} develops a likelihood-based inference procedure under label shift for a single survival endpoint, by imposing a parametric survival model on target data. Competing risks data has more complex structure. The label shift assumption needs a joint formulation of event time and cause simultaneously. Moreover, the parametric specification of the target survival model has limited flexibility in describing the event time distribution. Semiparametric models are more commonly used in survival analysis.

We develop a semiparametric transfer learning framework for the model inference and CIF prediction of the target population under the label shift assumption. The target CIFs are modeled jointly through semiparametric transformation models with unspecified baseline functions and link functions that can differ across causes, including PH and PO specifications as special cases. The training procedure uses the source data and the target covariates only, with no model assumption being introduced to the source population. A sieve likelihood based approach that incorporates nonparametric estimates of the marginal source CIFs and the empirical target covariate distribution is developed. Under regularity conditions, we establish the parameter identifiability, prove the consistency of the sieve estimators, and derive their convergence rates. We further show that the estimators of the target regression model are asymptotically normal. The numerical experiments include simulation studies evaluating the finite-sample performance on model inference and demonstrating the target prediction improvement for the proposed method, and an analysis of the SEER breast cancer data illustrating the real application to the cause-specific mortality prediction.

The remainder of the paper is organized as follows. Section~\ref{sec:cr} presents the proposed framework, including the necessary notation, the model formulation, and the training procedure based on sieve likelihood. Section~\ref{sec:cr-asymptotic} gives out the asymptotic properties of the resultant estimators. Section~\ref{sec:simulation} evaluates the finite-sample performance of the proposed method through simulation studies. Section~\ref{sec:real_data} illustrates the real application of the proposed method to target risk prediction in the SEER breast cancer data. Section~\ref{sec:discus} concludes with a discussion. Technical proofs and additional results are provided in the appendices.

\section{Methodology}\label{sec:cr}

\subsection{Notation and model specification}

Let $T$ denote a continuous event time, $C$ a censoring time, $\boldsymbol{Z}$ a vector of covariates of dimension $p$ with support $\mathcal{Z}$, and $J\in\{1,\ldots,K\}$ the cause of failure. We consider independent samples from a source population, denoted by $P$, with right-censored follow-up data and a target population, denoted by $Q$, with covariates only. Specifically, for the source subject $i$, we observe $X_i=\min(T_i,C_i)$, $\Delta_i=\mathbbm{1}(T_i\leq C_i)$, $D_i=\Delta_iJ_i$ with $D_i=0$ indicating censoring and $D_i=k$ indicating an observed failure from cause $k$, and covariates vector $\boldsymbol{Z}_i$. For the target subject $j$, we observe only the covariates vector, denoted by $\boldsymbol{Z}_j^Q$. Let the sample sizes of source and target data be $n_P$ and $n_Q$, respectively. Then the source sample is denoted by $\mathcal{D}_P=\{(X_i,D_i,\boldsymbol{Z}_i):i=1,\ldots,n_P\}$, and the target sample is $\mathcal{D}_Q=\{\boldsymbol{Z}_j^Q:j=1,\ldots,n_Q\}$.

Our aim is to estimate the target conditional cause-specific CIFs given the covariates, denoted by $F_{k,Q}(t\mid\boldsymbol{Z})=\mathsf{P}_Q(T\leq t,J=k\mid\boldsymbol{Z})$, $k=1,\ldots,K$. Because the competing events are mutually exclusive, the target CIFs must satisfy
\begin{equation*}
\sum_{k=1}^K F_{k,Q}(t\mid\boldsymbol{z})\leq1,
\qquad t\geq0,\quad \boldsymbol{z}\in\mathcal{Z}.
\end{equation*}
Then the target overall survival function is $S_Q(t\mid\boldsymbol{z})=\mathsf{P}_Q(T>t\mid\boldsymbol{Z}=\boldsymbol{z})=1-\sum_{k=1}^K F_{k,Q}(t\mid\boldsymbol{z})$. Following \citet{MaoLin2017}, we assume the target CIFs follow the semiparametric transformation model, that is,
\begin{equation}\label{eq:cr-model}
g_k(F_{k,Q}(t\mid\boldsymbol{Z}))
=H_k(t)+\boldsymbol{\beta}_k^\top\boldsymbol{Z},
\qquad k=1,\ldots,K,
\end{equation}
where $g_k(\cdot)$ is a known strictly increasing link function, $H_k(\cdot)$ is an unspecified increasing baseline transformation function, and $\boldsymbol{\beta}_k$ is the vector of the cause-specific regression coefficients in the target population. The link functions may differ across causes, providing flexibility in modeling covariate effects on the target CIFs. Define $\Lambda_k(t)=\exp(H_k(t))$. For the complementary log-log link $g_k(u)=\log(-\log(1-u))$, the CIF $F_{k,Q}(t\mid\boldsymbol{Z})=1-\exp(-\Lambda_k(t)\exp(\boldsymbol{\beta}_k^\top\boldsymbol{Z}))$, corresponding to the PH subdistribution model. For the logit link $g_k(u)=\log(u/(1-u))$, the CIF $F_{k,Q}(t\mid\boldsymbol{Z})=\Lambda_k(t)\exp(\boldsymbol{\beta}_k^\top\boldsymbol{Z})/(1+\Lambda_k(t)\exp(\boldsymbol{\beta}_k^\top\boldsymbol{Z}))$, which gives the PO model for subdistribution.

In the source population, we assume that $C$ is independent of $(T,J,\boldsymbol{Z})$ \citep{Zong2026}. This assumption allows for the  nonparametric estimation of the source CIFs and separates the censoring distribution from the target model parameters in the likelihood. 

Let $P_{\boldsymbol{Z}}$ and $Q_{\boldsymbol{Z}}$ denote the source and target covariate distributions. Without loss of generality, we assume $P_{\boldsymbol{Z}}$ and $Q_{\boldsymbol{Z}}$ have the densities denoted by $p_{\boldsymbol{Z}}(\boldsymbol{z})$ and $q_{\boldsymbol{Z}}(\boldsymbol{z})$, respectively. Moreover, let $p_{\boldsymbol{Z}\mid T,J}(\boldsymbol{z}\mid t,k)$ and $q_{\boldsymbol{Z}\mid T,J}(\boldsymbol{z}\mid t,k)$ be the conditional densities of $\boldsymbol{Z}$ given $T$ and $J$. Define $h_k(s)=\mathrm{d}g_k^{-1}(s)/\mathrm{d}s$.
Differentiating the cause-$k$ CIF in \eqref{eq:cr-model} with respect to $t$ gives the conditional target cause-$k$ subdensity of $T$ given $\boldsymbol{Z}$, denoted by
\begin{equation*}
q_k(t\mid\boldsymbol{z})=\mathrm{d}F_{k,Q}(t\mid\boldsymbol{z})/\mathrm{d}t
=H_k'(t)h_k(H_k(t)+\boldsymbol{\beta}_k^\top\boldsymbol{z}).
\end{equation*}
Integrating over the covariates gives the target cause-$k$ subdensities, denoted by $q_k(t)=\int q_k(t\mid\boldsymbol{z})\,q_{\boldsymbol{Z}}(\boldsymbol{z})\mathrm{d}\boldsymbol{z}$. The source cause-$k$ subdensities, denoted by $p_k(t)$, can be derived similarly. Label shift assumes the conditional distribution of the covariates given the event time and cause stays invariant for the source and target populations, that is, 
\begin{equation}\label{eq:cr-label-shift}
p_{\boldsymbol{Z}\mid T,J}(\boldsymbol{z}\mid t,k)
=q_{\boldsymbol{Z}\mid T,J}(\boldsymbol{z}\mid t,k),
\quad \boldsymbol{z}\in\mathcal{Z}, \ t\ge0, \  k=1,\ldots,K,
\end{equation}
while the marginal cause-$k$ subdensities $p_k(t)$ and $q_k(t)$ can be different.

\subsection{Likelihood and identifiability}

Under label shift, the conditional covariate distribution of the source data can be expressed in terms of the target CIF model. For event times with $q_k(t)>0$, Bayes' rule and \eqref{eq:cr-label-shift} give that 
\begin{equation*}
p_{\boldsymbol{Z}\mid T,J}(\boldsymbol{z}\mid t,k)
=\frac{q_k(t\mid\boldsymbol{z})q_{\boldsymbol{Z}}(\boldsymbol{z})}{q_k(t)}=\frac{q_{\boldsymbol{Z}}(\boldsymbol{z})h_k(H_k(t)+\boldsymbol{\beta}_k^\top\boldsymbol{z})}
{\displaystyle\int h_k(H_k(t)+\boldsymbol{\beta}_k^\top\boldsymbol{u})\,\mathrm{d}Q_{\boldsymbol{Z}}(\boldsymbol{u})}.
\end{equation*}
We estimate the target model parameters from the likelihood. 
Let $p_C(\cdot)$ and $G_C(t)=\mathsf{P}_P(C\geq t)$ denote the source censoring density and survival function, respectively. Write $\boldsymbol{\vartheta}=(\boldsymbol{\beta},\boldsymbol{H})$ for the target model parameters, where $\boldsymbol{\beta}=(\boldsymbol{\beta}_1^\top,\ldots,\boldsymbol{\beta}_K^\top)^\top$ and $\boldsymbol{H}=(H_1(\cdot),\ldots,H_K(\cdot))$. Then, the observed-data likelihood could be written as
\begin{equation}\label{eq:cr-likelihood}
\begin{aligned}
\mathcal{L}(\boldsymbol{\vartheta})
={}&
\prod_{i:D_i>0}\left[G_C(X_i)p_{D_i}(X_i)
p_{\boldsymbol{Z}\mid T,J}(\boldsymbol{Z}_i\mid X_i,D_i)\right]\\
&\times\prod_{i:D_i=0}\left[p_C(X_i)\sum_{k=1}^K\int_{X_i}^{\infty}
p_k(t)p_{\boldsymbol{Z}\mid T,J}(\boldsymbol{Z}_i\mid t,k)\,\mathrm{d}t\right]\times \prod_{j=1}^{n_Q}q_{\boldsymbol{Z}}(\boldsymbol{Z}_j^Q)\\
\propto{}&\prod_{i:D_i>0}
p_{\boldsymbol{Z}\mid T,J}(\boldsymbol{Z}_i\mid X_i,D_i)
\prod_{i:D_i=0}\left[\sum_{k=1}^K\int_{X_i}^{\infty}
p_k(t)p_{\boldsymbol{Z}\mid T,J}(\boldsymbol{Z}_i\mid t,k)\,\mathrm{d}t\right],
\end{aligned}
\end{equation}
where proportionality means omitting the factors independent of $\boldsymbol{\vartheta}$, with the marginal source event distributions and the target covariate distribution kept.

Let $\tau$ be the duration of the source follow-up study. Note that the source data identify $p_k(t)$ and $p_{\boldsymbol{Z}\mid T,J}(\boldsymbol{z}\mid t,k)$ under the assumed censoring mechanism, while the target data identify $q_{\boldsymbol{Z}}(\boldsymbol{z})$. Here, we write the conditional target subdensities $q_k(t\mid\boldsymbol{z})$ as $q_k(t\mid\boldsymbol{z};\boldsymbol{\vartheta})$ to emphasize that the subdensities depend on the target model parameters $\boldsymbol{\vartheta}$. To identify $\boldsymbol{\vartheta}$ under label shift, the following lemma gives a sufficient condition.

\begin{lemma}[Identifiability]\label{lem:cr-identifiability}
Assume that $\boldsymbol{\beta}_k\neq\boldsymbol{0}$ and $H_k(\cdot)$ is strictly increasing for each cause $k$, and the support of $Q_{\boldsymbol{Z}}$ contains a nonempty open set. The parameter $\boldsymbol{\vartheta}$ is identifiable on $(0,\tau]$ if, whenever $\boldsymbol{\vartheta}\neq\widetilde{\boldsymbol{\vartheta}}$, the ratio $q_k(t\mid\boldsymbol{z};\boldsymbol{\vartheta})/q_k(t\mid\boldsymbol{z};\widetilde{\boldsymbol{\vartheta}})$ depends on $\boldsymbol{z}$ for some cause $k$ and $t\in(0,\tau]$.
\end{lemma}
Under the assumptions of Lemma~\ref{lem:cr-identifiability}, the ratio condition holds for PH and PO links, including combinations with different links across causes. The lemma therefore provides a basis for estimating target CIFs from the source follow-up data and target covariates under label shift. The proof is provided in Appendix~\ref{app:cr-identifiability}.

\subsection{Estimation}

We use splines to approximate the transformation functions $H_k$. For the interval $[0,\tau]$, we use a partition $0=d_{k0}<d_{k1}<\cdots<d_{k,m_{0k}}=\tau$ for each cause $k$. For splines of degree $d$, repeating each boundary knot $d+1$ times yields $m_k=m_{0k}+d$ normalized B-spline basis functions $B_{k1}(\cdot),\ldots,B_{km_k}(\cdot)$ of order $d+1$, giving the approximation $H_k(t)\approx\sum_{r=1}^{m_k}\varphi_{kr}B_{kr}(t)$. With $n=n_P+n_Q$, we also denote $m_k$ by $m_{kn}$ to indicate its dependence on the sample size. Following \citet{ZhangHuaHuang2010}, we define the cause-specific spline sieve by
\begin{equation*}\label{eq:cr-spline-sieve}
\mathcal{H}_{k,n}=\bigg\{H_{k,n}:
H_{k,n}(t)=\sum_{r=1}^{m_{kn}}\varphi_{kr}B_{kr}(t),\; t\in[0,\tau],-L_n\leq\varphi_{k1}\leq\cdots\leq\varphi_{k m_{kn}}\leq M
\bigg\},
\end{equation*}
where $M$ is a fixed constant and $L_n=n_0^a$ for a fixed $a>0$, with $n_0=\min(n_P,n_Q)$. These restrictions ensure that $H_{k,n}$ is nondecreasing with $H_{k,n}(\tau)\leq M$. Together with a compact regression parameter space $\mathcal{B}_K\subset\mathbb{R}^{Kp}$, these function spaces define the joint sieve $\Theta_{K,n}=\mathcal{B}_K\times\prod_{k=1}^K\mathcal{H}_{k,n}$.

The marginal source CIFs are estimated by using the Aalen-Johansen estimator \citep{AalenJohansen1978}. Let $U_1<\cdots<U_L$ denote the distinct observed source event times. Define the risk set sizes $Y_l=\sum_i\mathbbm{1}(X_i\geq U_l)$, the event counts $N_{kl}=\sum_i\mathbbm{1}(X_i=U_l,D_i=k)$, and $N_l=\sum_kN_{kl}$, where $\mathbbm{1}(\cdot)$ stands for the indicator function. The estimator of $F_{k,P}(t)=\mathsf{P}_P(T\leq t,J=k)$ is given by $\widehat{F}_{k,P}(t)=\sum_{l:U_l\leq t}W_{kl}$, where $W_{kl}=\widehat{S}_P(U_l-)N_{kl}/Y_l$ and $\widehat{S}_P(U_l-)=\prod_{r<l}(1-N_r/Y_r)$. For the estimation of the target covariates marginal distribution, we use the empirical distribution $\widehat{Q}_{\boldsymbol{Z}}(\boldsymbol{z})=n_Q^{-1}\sum_j\mathbbm{1}(\boldsymbol{Z}_j^Q\le\boldsymbol{z})$, with the inequality interpreted componentwise.

Using the spline approximation, the model parameter collection $\boldsymbol{\vartheta}$ can be represented by a finite-dimensional parameter vector, denoted by $\boldsymbol{\theta}=(\boldsymbol{\beta}_1^\top,\boldsymbol{\varphi}_1^\top,\allowbreak\ldots,\boldsymbol{\beta}_K^\top,\boldsymbol{\varphi}_K^\top)^\top$, where $\boldsymbol{\varphi}_k=(\varphi_{k1},\ldots,\varphi_{km_k})^\top$ denotes the spline coefficient vector. Let $\eta_k(t,\boldsymbol{z})=\sum_{r=1}^{m_k}\varphi_{kr}B_{kr}(t)+\boldsymbol{\beta}_k^\top\boldsymbol{z}$ for $t\in[0,\tau]$. Substituting these approximations and estimates into \eqref{eq:cr-likelihood} and omitting the terms that do not involve $\boldsymbol{\theta}$, we obtain the following plug-in sieve log-likelihood
\begin{equation}\label{eq:cr-working-loglik}
\begin{aligned}
\ell(\boldsymbol{\theta})
={}&\sum_{i:D_i>0}
\log\left(
\frac{h_{D_i}(\eta_{D_i}(X_i,\boldsymbol{Z}_i))}
{n_Q^{-1}\sum_{j=1}^{n_Q}h_{D_i}(\eta_{D_i}(X_i,\boldsymbol{Z}_j^Q))}
\right)\\
&+\sum_{i:D_i=0}
\log\left(
\sum_{k=1}^K
\sum_{l:U_l>X_i}W_{kl}
\frac{h_k(\eta_k(U_l,\boldsymbol{Z}_i))}
{n_Q^{-1}\sum_{j=1}^{n_Q}h_k(\eta_k(U_l,\boldsymbol{Z}_j^Q))}
\right).
\end{aligned}
\end{equation}
Since each CIF does not decrease over time, the probability constraint on $[0,\tau]$ reduces to $\sum_{k=1}^K F_{k,Q}(\tau\mid\boldsymbol{z})\leq1$. Using the property of the B-spline endpoint $H_{k,n}(\tau)=\varphi_{k m_{kn}}$ \citep{Schumaker2007}, we estimate the regression and spline coefficients by solving the following constrained optimization problem
\begin{equation}\label{eq:cr-constrained-estimator}
\begin{aligned}
\widehat{\boldsymbol{\theta}}
={}&\operatorname*{arg\,max}_{\boldsymbol{\theta}}\ell(\boldsymbol{\theta})\\
\text{subject to}\quad
&\varphi_{k1}\leq\cdots\leq\varphi_{km_k},
\quad k=1,\ldots,K,\\
&\sum_{k=1}^K g_k^{-1}(\varphi_{km_k}
+\boldsymbol{\beta}_k^\top\boldsymbol{z})\leq1,
\quad \boldsymbol{z}\in\mathcal{Z}.
\end{aligned}
\end{equation}
We solve \eqref{eq:cr-constrained-estimator} by using the sequential least squares programming (SLSQP) algorithm in the R package \texttt{nloptr}, treating the coefficient ordering as linear constraints and evaluating the CIF constraint at a finite set of covariate values. Let $\widehat{\boldsymbol{\vartheta}}=(\widehat{\boldsymbol{\beta}},\widehat{\boldsymbol{H}})$ denote the sieve estimator obtained from $\widehat{\boldsymbol{\theta}}$, where $\widehat{\boldsymbol{H}}=(\widehat{H}_{1},\allowbreak\ldots,\allowbreak\widehat{H}_{K})$ with $\widehat{H}_{k}(t)=\sum_{r=1}^{m_{kn}}\widehat{\varphi}_{kr}B_{kr}(t)$ for each $k$. The resulting estimators give out the fitted target CIFs $\widehat{F}_{k,Q}(t\mid\boldsymbol{z})=g_k^{-1}(\widehat{\eta}_k(t,\boldsymbol{z}))$ and the overall survival function $\widehat{S}_Q(t\mid\boldsymbol{z})=1-\sum_k\widehat{F}_{k,Q}(t\mid\boldsymbol{z})$.

\section{Theoretical Results}\label{sec:cr-asymptotic}

Let $\boldsymbol{\vartheta}_0=(\boldsymbol{\beta}_0,\boldsymbol{H}_0)$ denote the true parameter. In $[0,\tau]$, we measure the distance between any two parameter values $\boldsymbol{\vartheta}$ and $\widetilde{\boldsymbol{\vartheta}}$ by $d_K(\boldsymbol{\vartheta},\widetilde{\boldsymbol{\vartheta}})=\|\boldsymbol{\beta}-\widetilde{\boldsymbol{\beta}}\|+\sum_{k=1}^K\|\Lambda_k-\widetilde{\Lambda}_k\|_{L_2(F_{k,P})}$, where $\Lambda_k(t)=\exp(H_k(t))$ and $\|f(\cdot)\|_{L_2(F_{k,P})}=[\int_0^\tau f(t)^2p_k(t)\,\mathrm{d}t]^{1/2}$ is defined with respect to the marginal source cause-$k$ CIF $F_{k,P}$. For the asymptotic analysis, assume that the source event time is supported on $[0,\tau]$, with $0<c_k\leq p_k(t)\leq C_k<\infty$ for each cause $k$ and all $t\in [0,\tau]$. We also assume the identifiability condition in Lemma~\ref{lem:cr-identifiability}.

To describe the growth of the sieve relative to the sample sizes, let $M_n=\sum_{k=1}^Km_{kn}$ denote the total spline dimension. The number of causes $K$ is fixed, with $m_{kn}\asymp M_n$ for each cause. Moreover, for each cause, the partition $0=d_{k0}<\cdots<d_{k,m_{0k}}=\tau$ satisfies $\max_r(d_{kr}-d_{k,r-1})=O(m_{kn}^{-1})$ and has uniformly bounded ratios of adjacent interval lengths. We take $d_{kr}=\tau(r/m_{0k})^\gamma$ with a fixed $\gamma>2s$ \citep{Schumaker2007}. We assume the following regularity conditions.
\begin{enumerate}[{\it C1}]
\item The covariate support $\mathcal{Z}$ is compact, and the covariance matrix of the target covariate, $\operatorname{Cov}_Q(\boldsymbol{Z})$, is positive definite. The source censoring time satisfies that $\mathsf{P}_P(C\ge\tau)=\mathsf{P}_P(C=\tau)>0$, and its cumulative hazard $\Lambda_C$ is continuous on $[0,\tau)$.

\item The true regression parameter $\boldsymbol{\beta}_0$ is an interior point of a compact parameter space denoted by $\mathcal{B}_K$. For some integer $s\geq 2$ with $d+1\geq s+2$, each true baseline function $\Lambda_{k0}$ is $s$ times continuously differentiable on $[0, \tau]$, with $\Lambda_{k0}(0)=0$ and $\Lambda_{k0}'(t)>0$ for all $t\in[0, \tau]$.

\item For each cause $k$, the function $g_k^{-1}(\log (u))$, defined for $u>0$, has a four times continuously differentiable extension to $[0,\infty)$ that vanishes at zero and has a strictly positive first derivative on $[0,\infty)$.

\item For all feasible $\boldsymbol{\vartheta}$ in a neighborhood of $\boldsymbol{\vartheta}_0$, $\mathsf{E}_{\mathsf{P}_O}[m_{\boldsymbol{\vartheta}}-m_{\boldsymbol{\vartheta}_0}]\leq-c_0d_K^2(\boldsymbol{\vartheta},\boldsymbol{\vartheta}_0)$ for some $c_0>0$, where $\mathsf{P}_O$ denotes the distribution of a source observation $O=(X,D,\boldsymbol{Z})$, and $m_{\boldsymbol{\vartheta}}$ denotes its log-likelihood contribution.

\item $n_P,n_Q\to\infty$, $M_n\to\infty$, and $M_n\log(n_0)/n_0\to0$.

\item $n_P/n\to\rho\in(0,1)$ and $M_n= n_0^{\nu+o(1)}$ with $3/(8s)<\nu<1/4$. For $\boldsymbol{\alpha}_r^*(\cdot)$ in \eqref{eq:cr-least-favorable}, $\Lambda_{k0}(\cdot)\alpha_{r,k}^*(\cdot)$ belongs to $C^s([0, \tau])$ for each cause $k$.

\item At the true parameter value, $\sup_{\boldsymbol{z}\in\mathcal{Z}}\sum_{k=1}^KF_{k,Q}(\tau\mid\boldsymbol{z})\leq1-\delta$ for some $\delta>0$.
\end{enumerate}
Conditions {\it C1}, {\it C2}, and {\it C7} are standard assumptions frequently employed in semiparametric competing risks analysis \citep{ZhangHuaHuang2010,MaoLin2017}. Condition {\it C3} imposes smoothness and positivity on link functions and is satisfied by both PH and PO links \citep{ZengLinLin2008}. Condition {\it C4} aligns with a similar assumption presented in \citet{Zhou2017}. Condition {\it C5} controls the growth of the spline dimension relative to the sample sizes \citep{ShenWong1994}. Condition {\it C6} provides the rate and smoothness requirements for asymptotic normality.

The following two theorems give the asymptotic properties of the proposed estimators.

\begin{theorem}[Consistency and rate of convergence]\label{th:cr-consistency-rate}
Under {\it C1}-{\it C5}, $d_K(\widehat{\boldsymbol{\vartheta}},\boldsymbol{\vartheta}_0)$ converges in probability to $0$ and $d_K(\widehat{\boldsymbol{\vartheta}},\boldsymbol{\vartheta}_0)=O_p(M_n^{-s}+\sqrt{M_n\log(n_0)/n_0})$.
\end{theorem}

\noindent Theorem~\ref{th:cr-consistency-rate} establishes the consistency of the regression coefficients and $\Lambda_k(\cdot)$ as both sample sizes increase. Choosing $M_n\asymp (n_0/\log(n_0))^{1/(2s+1)}$ balances the spline approximation and sampling errors, giving $d_K(\widehat{\boldsymbol{\vartheta}},\boldsymbol{\vartheta}_0)=O_p[(n_0/\log(n_0))^{-s/(2s+1)}]$.

\begin{theorem}[Asymptotic normality]\label{th:cr-normality}
Under {\it C1}-{\it C7}, $\sqrt{n}(\widehat{\boldsymbol{\beta}}-\boldsymbol{\beta}_0)$ converges in distribution to a normal distribution with mean vector $\boldsymbol{0}$ and covariance matrix $\Sigma_{\boldsymbol{\beta},K}$, with the specific form given in Appendix~\ref{app:cr-normality}.
\end{theorem}

\noindent Theorem~\ref{th:cr-normality} establishes the root-$n$ consistency and asymptotic normality of the target regression estimators, providing a basis for inference. 

With the spline basis fixed, we estimate the asymptotic covariance matrix of $\widehat{\boldsymbol{\beta}}$ as follows. Let $\boldsymbol{s}_i$ denote $\partial\ell_i(\boldsymbol{\theta})/\partial\boldsymbol{\theta}$ evaluated at $\widehat{\boldsymbol{\theta}}$, where $\ell_i$ is the contribution of the source subject $i$ to \eqref{eq:cr-working-loglik}, with the Aalen-Johansen estimator and the target empirical distribution being fixed when differentiating. Let $\widehat{J}=n_P^{-1}\sum_i\boldsymbol{s}_i\boldsymbol{s}_i^\top$ denote the outer-product estimate of the information matrix. Let $\widehat{\Omega}_P$ and $\widehat{\Omega}_Q$ denote the empirical covariance matrices of the source and target influence functions for the average score, as defined in Appendix~\ref{app:variance}. The covariance estimator is given by
\begin{equation*}
\widehat{V}_{\boldsymbol{\beta}}
=E_{\boldsymbol{\beta}}\widehat{J}^{-1}
\left(\frac{\widehat{\Omega}_P}{n_P}+\frac{\widehat{\Omega}_Q}{n_Q}\right)
(\widehat{J}^{-1})^\top E_{\boldsymbol{\beta}}^\top,
\end{equation*}
where $E_{\boldsymbol{\beta}}=\operatorname{diag}[(I_p,\boldsymbol{0}_{p\times m_1}),\ldots,(I_p,\boldsymbol{0}_{p\times m_K})]$, so that $E_{\boldsymbol{\beta}}\boldsymbol{\theta}=\boldsymbol{\beta}$. Here $I_p$ is the $p\times p$ identity matrix.

\section{Simulation Studies}\label{sec:simulation}

\subsection{Simulation settings}

In this section, we evaluate the finite-sample performance of the proposed method for the estimation, inference, and target CIF prediction through some simulation studies. We consider two causes of failure, i.e., $K=2$. The target CIFs follow the transformation model in \eqref{eq:cr-model}, with three link combinations, PH/PH, PO/PO, and PO/PH, where the first and second links correspond to causes 1 and 2, respectively. Target covariates $Z_1$ and $Z_2$ are generated independently, with $Z_1$ taking values $-1$ and $1$ with equal probabilities and $Z_2$ following the uniform distribution on $(-\sqrt{3},\sqrt{3})$. The regression coefficients are set to $\boldsymbol{\beta}_{10}=(0.8,-0.8)^\top$ and $\boldsymbol{\beta}_{20}=(0.8,0.8)^\top$. For each cause, the transformation function is $H_{k0}(t)=\log(\rho_k(1-\exp(-t)))$, with $\rho_k=0.18$ for a PH link and $\rho_k=0.4$ for a PO link.

To construct source samples satisfying label shift, we first generate event times from an exponential distribution with rate $0.9$ and assign causes with equal probabilities, independently of event time. Given the event time and cause, the source covariates are then drawn from the corresponding target conditional distribution obtained by Bayes' rule. The censoring times are generated independently from exponential distributions which are chosen to yield source censoring proportions of $20\%$ or $40\%$. We consider sample-size pairs $(n_P,n_Q)=(600,400)$ and $(1200,800)$, with $1,000$ replications for each setting.

In estimation, for the splines, we set $d=3$ with four interior knots placed at equally spaced empirical quantiles of the observed source event times. The boundary knots are placed at the smallest and largest of these event times. 
The results of the estimation of the parametric part in model (\ref{eq:cr-model}) are summarized by bias, mean squared error (MSE), empirical standard deviation (ESD), average estimated standard error (ASE), and empirical coverage probability (CP) of nominal $95\%$ confidence intervals.

In prediction for the target CIF, we compare the proposed method with the following four methods.
\begin{itemize}
\item[1.] CIF-Reg. Separate CIF regressions use the Fine-Gray model \citep{FineGray1999} for PH, implemented in the \texttt{survival} package, or the proportional odds CIF model of \citet{Eriksson2015} for PO, implemented in the \texttt{timereg} package.
\item[2.] TransCR. The joint CIF transformation model of \citet{MaoLin2017} is fitted by nonparametric maximum likelihood.
\item[3.] RSF. Competing risks random forests are fitted using the \texttt{randomForestSRC} package \citep{Ishwaran2014}.
\item[4.] Zong-LS. We adapt the label-shift method of \citet{Zong2026} to fit a Weibull PH model for each cause. Other-cause events are treated as censored, and the fitted cause-specific hazards are combined to obtain CIFs.
\end{itemize}
CIF-Reg, TransCR, and RSF use only source data, whereas Zong-LS and the proposed method also use target training covariates.

In each replication, all the methods are evaluated on an independent target test sample of 5,000 individuals. We report the integrated Brier score (IBS) \citep{Graf1999,Ishwaran2014} and the cause-specific C-index \citep{Wolbers2014}. IBS is calculated over the interval from zero to the largest observed follow-up time in each test sample, and the C-index uses predicted CIFs at that endpoint. Smaller IBS values indicate lower prediction error, and larger C-indices indicate better discrimination.

\subsection{Results}\label{subsec:sim_result}

For estimation, the results under the source censoring percentage of $40\%$ are presented in Tables~\ref{tab:estimation-600-400-40} and \ref{tab:estimation-1200-800-40}, and the corresponding results under the censoring percentage of $20\%$ are reported in Appendix~\ref{app:simulation}. Note that the proposed estimators exhibit small biases in all three combinations of links. Increasing the source and target sample sizes improves the estimation precision, with the MSEs approximately halved when the sample sizes are doubled. 
The lower censoring percentage further reduces the MSEs and ESDs, as more source observations provide complete information on the event time and cause. These improvements occur for both causes, including the PO/PH setting with different links across the causes. ASEs are close to or slightly larger than ESDs, and empirical CPs are generally close to the nominal level $95\%$.

For prediction, the results under the source censoring percentage of $40\%$ are summarized in Tables~\ref{tab:prediction-600-400-40} and \ref{tab:prediction-1200-800-40}, and the results under the censoring percentage of $20\%$ are given in Appendix~\ref{app:simulation}. Note that the proposed method achieves the lowest IBS and highest C-index for both causes in all three link combinations. Its advantage over CIF-Reg, TransCR, and RSF persists as the sample sizes increase. These source-only methods include flexible joint CIF models and nonparametric forests, but they do not account for label shift. Larger source sample sizes improve the estimation of the source distribution but do not correct for the shift in the distribution of event time and cause. 
For example, under PH/PH link with $(n_P,n_Q)=(1200,800)$, the proposed method reduces the IBS for cause 1 by $31.4\%$ relative to TransCR, which has the lowest IBS among the competing methods. 
Although Zong-LS incorporates the target covariates, its Weibull PH specification for the cause-specific hazards does not match the target event distributions considered here. This model misspecification may contribute to its larger prediction errors. 
The proposed method improves on this adaptation across all three link combinations, including PO/PH, supporting a formulation that models the target CIFs jointly under label shift in event time and cause. 

\begin{figure}[htbp]
\centering
\includegraphics[width=\textwidth]{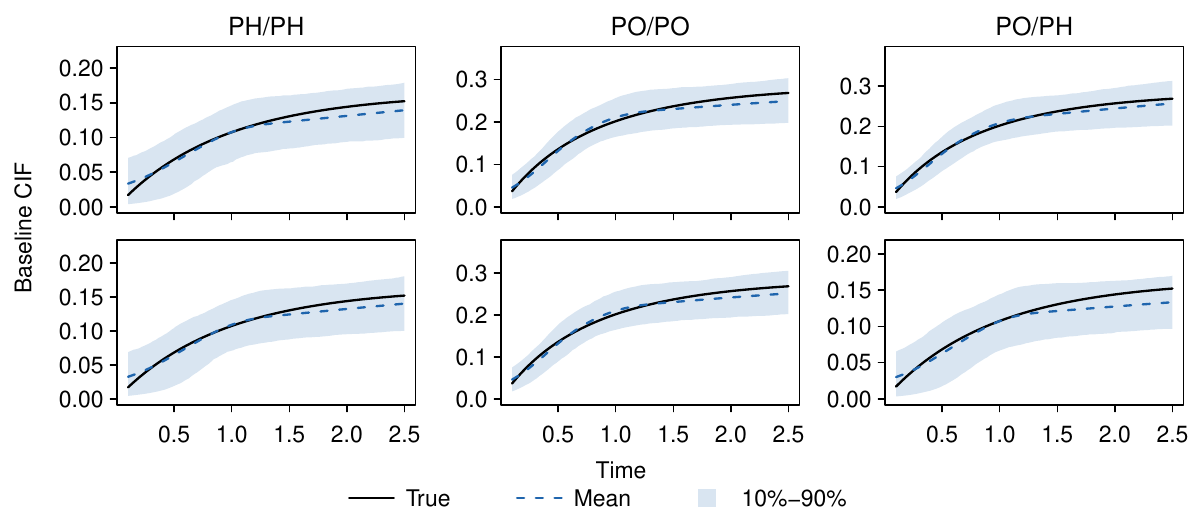}
\caption{Baseline CIF estimates for $(n_P,n_Q)=(1200,800)$ and source censoring percentage of $20\%$. Rows correspond to causes 1 and 2 and shading shows the pointwise 10th to 90th percentiles.}
\label{fig:baseline-1200-800-20}
\end{figure}

Figure~\ref{fig:baseline-1200-800-20} illustrates the estimation of the baseline CIFs $F_{k,Q}(t\mid\boldsymbol{0})$ for $(n_P,n_Q)=(1200,800)$ under source censoring percentage of $20\%$. The mean estimates capture the overall shapes of the true curves in the three link combinations. 

\noindent{\bf Remark}: Some additional sensitivity analyses are conducted to evaluate the proposed method under the departures from independent source censoring and label shift assumption. The results reveal that the estimation and prediction performance of the proposed approach remain satisfactory under moderate departures. The details are given in Appendix~\ref{app:sensitivity}.

\begin{table}[htbp]
\centering
\caption{Estimation results of the regression parameters for $(n_P,n_Q)=(600,400)$ and source censoring percentage of $40\%$.}
\label{tab:estimation-600-400-40}
\resizebox{\textwidth}{!}{%
\begin{tabular}{@{}ccccccccccccc@{}}
\toprule
\multirow{2}{*}{Link} & \multirow{2}{*}{Cause} & \multicolumn{5}{c}{$\beta_{k1}$} &  & \multicolumn{5}{c}{$\beta_{k2}$} \\ \cmidrule(lr){3-7} \cmidrule(l){9-13} 
 &  & Bias & MSE & ESD & ASE & CP &  & Bias & MSE & ESD & ASE & CP \\ \midrule
PH/PH & 1 & 0.0327 & 0.0223 & 0.1458 & 0.1565 & 0.950 &  & -0.0631 & 0.0257 & 0.1474 & 0.1641 & 0.947 \\
 & 2 & 0.0283 & 0.0219 & 0.1454 & 0.1552 & 0.962 &  & 0.0499 & 0.0231 & 0.1435 & 0.1620 & 0.957 \\
PO/PO & 1 & 0.0171 & 0.0284 & 0.1676 & 0.1833 & 0.956 &  & -0.0487 & 0.0303 & 0.1673 & 0.1888 & 0.954 \\
 & 2 & 0.0091 & 0.0272 & 0.1648 & 0.1823 & 0.959 &  & 0.0492 & 0.0290 & 0.1632 & 0.1887 & 0.965 \\
PO/PH & 1 & 0.0362 & 0.0300 & 0.1695 & 0.1807 & 0.950 &  & -0.0702 & 0.0319 & 0.1643 & 0.1858 & 0.960 \\
 & 2 & 0.0125 & 0.0182 & 0.1345 & 0.1601 & 0.964 &  & 0.0312 & 0.0213 & 0.1426 & 0.1665 & 0.970\\
 \bottomrule
\end{tabular}%
}
\end{table}

\begin{table}[htbp]
\centering
\caption{Estimation results of the regression parameters for $(n_P,n_Q)=(1200,800)$ and source censoring percentage of $40\%$.}
\label{tab:estimation-1200-800-40}
\resizebox{\textwidth}{!}{%
\begin{tabular}{@{}ccccccccccccc@{}}
\toprule
\multirow{2}{*}{Link} & \multirow{2}{*}{Cause} & \multicolumn{5}{c}{$\beta_{k1}$} &  & \multicolumn{5}{c}{$\beta_{k2}$} \\ \cmidrule(lr){3-7} \cmidrule(l){9-13} 
 &  & Bias & MSE & ESD & ASE & CP &  & Bias & MSE & ESD & ASE & CP \\ \midrule
PH/PH & 1 & 0.0226 & 0.0109 & 0.1020 & 0.1110 & 0.952 &  & -0.0356 & 0.0121 & 0.1042 & 0.1168 & 0.958 \\
 & 2 & 0.0226 & 0.0114 & 0.1045 & 0.1114 & 0.956 &  & 0.0407 & 0.0135 & 0.1090 & 0.1170 & 0.947 \\
PO/PO & 1 & 0.0083 & 0.0142 & 0.1191 & 0.1299 & 0.964 &  & -0.0319 & 0.0146 & 0.1165 & 0.1340 & 0.959 \\
 & 2 & 0.0112 & 0.0147 & 0.1208 & 0.1301 & 0.958 &  & 0.0309 & 0.0143 & 0.1156 & 0.1340 & 0.964 \\
PO/PH & 1 & 0.0225 & 0.0151 & 0.1207 & 0.1281 & 0.953 &  & -0.0457 & 0.0170 & 0.1222 & 0.1310 & 0.952 \\
 & 2 & 0.0101 & 0.0096 & 0.0973 & 0.1129 & 0.965 &  & 0.0265 & 0.0114 & 0.1034 & 0.1180 & 0.962 \\ \bottomrule
\end{tabular}%
}
\end{table}

\begin{table}[htbp]
\centering
\caption{Prediction performance for $(n_P,n_Q)=(600,400)$ and source censoring percentage of $40\%$.}
\label{tab:prediction-600-400-40}
\resizebox{0.85\textwidth}{!}{%
\begin{tabular}{@{}cccccccccc@{}}
\toprule
\multirow{2}{*}{Method} & \multirow{2}{*}{Cause} & \multicolumn{2}{c}{PH/PH} &  & \multicolumn{2}{c}{PO/PO} &  & \multicolumn{2}{c}{PO/PH} \\ \cmidrule(lr){3-4} \cmidrule(lr){6-7} \cmidrule(l){9-10}
 &  & IBS & C-index &  & IBS & C-index &  & IBS & C-index \\ \midrule
CIF-Reg & 1 & 0.2199 & 0.7120 &  & 0.2122 & 0.6945 &  & 0.2256 & 0.6778 \\
 & 2 & 0.2205 & 0.7107 &  & 0.2108 & 0.6942 &  & 0.1984 & 0.7289 \\
TransCR & 1 & 0.2070 & 0.7030 &  & 0.2162 & 0.6808 &  & 0.2222 & 0.6737 \\
 & 2 & 0.2065 & 0.7025 &  & 0.2146 & 0.6808 &  & 0.2010 & 0.7100 \\
RSF & 1 & 0.2206 & 0.6857 &  & 0.2248 & 0.6424 &  & 0.2396 & 0.6328 \\
 & 2 & 0.2215 & 0.6836 &  & 0.2250 & 0.6398 &  & 0.2024 & 0.6934 \\
Zong-LS & 1 & 0.2638 & 0.6327 &  & 0.2672 & 0.6118 &  & 0.3034 & 0.6702 \\
 & 2 & 0.2650 & 0.6325 &  & 0.2680 & 0.6004 &  & 0.3496 & 0.5088 \\
Proposed & 1 & 0.1495 & 0.7697 &  & 0.1826 & 0.7315 &  & 0.1903 & 0.7310 \\
 & 2 & 0.1506 & 0.7699 &  & 0.1824 & 0.7313 &  & 0.1441 & 0.7698 \\ \bottomrule
\end{tabular}%
}
\end{table}

\begin{table}[htbp]
\centering
\caption{Prediction performance for $(n_P,n_Q)=(1200,800)$ and source censoring percentage of $40\%$.}
\label{tab:prediction-1200-800-40}
\resizebox{0.85\textwidth}{!}{%
\begin{tabular}{@{}cccccccccc@{}}
\toprule
\multirow{2}{*}{Method} & \multirow{2}{*}{Cause} & \multicolumn{2}{c}{PH/PH} &  & \multicolumn{2}{c}{PO/PO} &  & \multicolumn{2}{c}{PO/PH} \\ \cmidrule(lr){3-4} \cmidrule(lr){6-7} \cmidrule(l){9-10}
 &  & IBS & C-index &  & IBS & C-index &  & IBS & C-index \\ \midrule
CIF-Reg & 1 & 0.2215 & 0.7121 &  & 0.2112 & 0.6946 &  & 0.2252 & 0.6792 \\
 & 2 & 0.2195 & 0.7125 &  & 0.2119 & 0.6949 &  & 0.1996 & 0.7299 \\
TransCR & 1 & 0.2082 & 0.7015 &  & 0.2149 & 0.6810 &  & 0.2213 & 0.6745 \\
 & 2 & 0.2069 & 0.7020 &  & 0.2156 & 0.6812 &  & 0.2022 & 0.7096 \\
RSF & 1 & 0.2230 & 0.6826 &  & 0.2269 & 0.6387 &  & 0.2420 & 0.6292 \\
 & 2 & 0.2238 & 0.6824 &  & 0.2277 & 0.6387 &  & 0.2046 & 0.6927 \\
Zong-LS & 1 & 0.2317 & 0.6541 &  & 0.2342 & 0.6237 &  & 0.2843 & 0.6872 \\
 & 2 & 0.2311 & 0.6547 &  & 0.2339 & 0.6265 &  & 0.3582 & 0.4758 \\
Proposed & 1 & 0.1429 & 0.7707 &  & 0.1787 & 0.7321 &  & 0.1833 & 0.7322 \\
 & 2 & 0.1437 & 0.7706 &  & 0.1791 & 0.7320 &  & 0.1402 & 0.7707 \\ \bottomrule
\end{tabular}%
}
\end{table}

\section{Real Data Analysis}\label{sec:real_data}
We apply the proposed method to a sample of women aged 65 years or older at breast cancer diagnosis from the SEER data introduced in Section~\ref{sec:intro}. For the older patients, assessment of the potential benefits of breast cancer treatment requires consideration of life expectancy and competing mortality \citep{Biganzoli2021}. Women diagnosed in 2010 and 2015 form the source and target samples, respectively, comprising 1,475 and 2,940 patients. We combine the historical follow-up data with the target baseline covariates to predict breast cancer death and other-cause death. The target sample is partitioned into two parts, with $30\%$ for training and $70\%$ for testing. Only the baseline covariates of the training sample are used for estimation, and the outcomes of the test sample are used for prediction evaluation. Table~\ref{tab:real-cohort} summarizes the observed deaths and censoring in each sample. 

\begin{table}[tbp]
\centering
\caption{Source and target samples in the SEER breast cancer analysis.}
\label{tab:real-cohort}
\small
\begin{tabular}{lrrrr}
\toprule
Sample & $n$ & Breast cancer deaths & Other-cause deaths & Censored (\%) \\
\midrule
Source & 1,475 & 367 & 917 & 191 (12.95\%) \\
Target training & 882 & 89 & 155 & 638 (72.34\%) \\
Target testing & 2,058 & 204 & 382 & 1,472 (71.53\%) \\
\bottomrule
\end{tabular}
\end{table}

The covariates used in the analysis include age at diagnosis, tumor size, the number of positive lymph nodes, histological grade, and estrogen receptor (ER) status, all used in breast cancer prognostic analyses \citep{Mook2011}. Age at diagnosis, tumor size, and the number of positive lymph nodes are standardized using the means and the standard deviations of the source data. Grade is entered as an ordinal variable with three levels, coded as 1 for grade I, 2 for grade II, and 3 for grades III/IV. ER status is coded as 1 for positive and 0 for negative.

Figure~\ref{fig:real-aj} shows lower cumulative incidence for both causes in the target population, with Gray's tests yielding $p<0.01$ for each cause \citep{Gray1988}. These marginal differences are compatible with label shift, which further requires the conditional covariate distribution given the event time and cause to remain invariant. Following \citet{LeeMaZhao2025}, we examine this condition among the observed deaths by testing the conditional independence between domain membership and each covariate given event time, separately for each cause, using the \texttt{CondIndTests} package in R. Most covariates show no significant conditional association with domain membership, providing some empirical support for applying the proposed method to these data. The individual test results are reported in Table~\ref{tab:real-conditional-tests} of Appendix~\ref{app:real-data}. 

We compare the prediction performance of the proposed method with that of the methods described in Section~\ref{sec:simulation}, using the target test sample of 2,058 women. 
For the proposed method, CIF-Reg, and TransCR, we fit the models with PH/PH, PH/PO, PO/PH, and PO/PO links. For brevity, Table~\ref{tab:real-prediction} shows the combination with the smallest mean of the two cause-specific IBS values for each method, and the results for all combinations are reported in Table~\ref{tab:real-all-links} of Appendix~\ref{app:real-data}.

\begin{table}[tbp]
\centering
\caption{Target prediction performance for the SEER breast cancer data.}
\label{tab:real-prediction}
\small
\begin{tabular}{cccccc}
\toprule
\multirow{2}{*}{Method} & \multirow{2}{*}{Link} & \multicolumn{2}{c}{Breast cancer death} & \multicolumn{2}{c}{Other-cause death} \\ \cmidrule(lr){3-4} \cmidrule(l){5-6}
 &  & IBS & C-index & IBS & C-index \\ \midrule
CIF-Reg & PO/PO & 0.05203 & 0.6564 & 0.07700 & 0.6568 \\
TransCR & PH/PO & 0.05470 & 0.5385 & 0.07844 & 0.6367 \\
RSF & -- & 0.05255 & 0.6358 & 0.07779 & 0.6474 \\
Zong-LS & -- & 0.05412 & 0.6530 & 0.07545 & 0.6810 \\
Proposed & PH/PO & 0.05006 & 0.6914 & 0.07285 & 0.6795 \\
\bottomrule
\end{tabular}
\end{table}

Among the models reported in Table~\ref{tab:real-prediction}, the proposed method with PH/PO links has the lowest IBS for both causes. 
For the breast cancer death, its IBS is $0.05006$, compared with $0.05203$ for CIF-Reg, the strongest comparator for this outcome. Its C-index is also the highest, at $0.6914$, compared with $0.6564$ for CIF-Reg. For other-cause death, the proposed method yields a lower IBS than that of Zong-LS, with $0.07285$ versus $0.07545$, and a comparable C-indices of $0.6795$ and $0.6810$, respectively. 
These results indicate that the proposed method improves the prediction of the breast cancer death and other-cause death, providing information for assessing potential treatment benefits in older patients.

Table~\ref{tab:real-regression} presents the regression estimates of the proposed model with PH/PO links. Women with older age at diagnosis are associated with the higher cumulative incidence of both the breast cancer death and other-cause death. For the breast cancer death, the estimates indicate higher risk with larger tumors, more positive lymph nodes, higher grade, and lower risk with ER-positive disease. All the five covariates are statistically significant at the $0.05$ level for this cause. 
For the other-cause death, only age and ER status are statistically significant. 
The overall pattern of the associations with the breast cancer death is generally consistent with previous findings on breast cancer prognosis \citep{Taylor2023}.

\begin{table}[tbp]
\centering
\caption{Estimation results of regression parameters with PH/PO links in the SEER breast cancer analysis.}
\label{tab:real-regression}
\small
\begin{tabular}{lrrrr}
\toprule
\multirow{2}{*}{Covariate} & \multicolumn{2}{c}{Breast cancer death} & \multicolumn{2}{c}{Other-cause death} \\
\cmidrule(lr){2-3}\cmidrule(lr){4-5}
& Estimate (SE) & $p$ & Estimate (SE) & $p$ \\
\midrule
Age & 0.2394 (0.0706) & $<0.001$ & 0.9194 (0.1319) & $<0.001$ \\
Tumor size & 0.3499 (0.0654) & $<0.001$ & -0.0090 (0.0687) & 0.896 \\
Positive nodes & 0.1441 (0.0665) & 0.030 & 0.0626 (0.0677) & 0.355 \\
Grade & 0.3635 (0.1052) & $<0.001$ & -0.1431 (0.1021) & 0.161 \\
ER & -0.5851 (0.2000) & 0.003 & -0.5278 (0.2294) & 0.021 \\
\bottomrule
\end{tabular}
\end{table}

\section{Discussion}\label{sec:discus}

We develop a semiparametric transfer learning framework for estimation and prediction of competing risks data under label shift. 
The target CIFs are modeled through semiparametric transformation models with unspecified baseline functions and links that may differ across causes. 
The sieve likelihood is adopted to combine the right-censored source observations with the target covariates, without requiring a source regression model. 
We establish the parameter identifiability and derive the asymptotic properties of the resultant estimators. 
The simulation studies are conducted to evaluate the finite-sample performance of the proposed method, showing that our method has a positive effect on transferring the source information to improve target prediction under label shift. 
An application to the SEER breast cancer data further illustrates the method's usefulness in predicting the event time to the breast cancer death and other-cause death.

There exist several limitations for the proposed approach. Firstly, the current framework assumes independent censoring in the source population for the sake of identifiability, which is quite strong in the context of survival analysis. Extending the method to the more common assumption of the covariate-dependent or informative censoring requires further investigation. Secondly, further refinement of the target model may improve the finite-sample accuracy of the baseline estimation. Finally, the framework relies on the label shift assumption, and relaxing it to accommodate more general distribution shifts would broaden its applicability. All these may become meaningful topics for the future research.

\section*{Data Availability Statement}
The data analyzed in Section~\ref{sec:real_data} were obtained from the Surveillance, Epidemiology, and End Results Program and are available at \href{https://seer.cancer.gov}{https://seer.cancer.gov}.

\appendix
\numberwithin{equation}{section}
\renewcommand{\thesection}{\Alph{section}}
\renewcommand{\theequation}{\Alph{section}\arabic{equation}}
\setcounter{equation}{0}

\section{Proofs}\label{app:cr-proofs}

\subsection{Proof of Lemma~\ref{lem:cr-identifiability}}\label{app:cr-identifiability}

Under the assumed censoring mechanism, $G_C$ is identifiable from the observed source distribution \citep{Andersen1993}. For each cause $k=1,\ldots,K$,
\begin{equation*}
\mathsf{P}_P(X\in\mathrm{d}t,D=k,\boldsymbol{Z}\in\mathrm{d}\boldsymbol{z})
=G_C(t)\mathsf{P}_P(T\in\mathrm{d}t,J=k,\boldsymbol{Z}\in\mathrm{d}\boldsymbol{z}).
\end{equation*}
Thus, since $G_C(t)>0$ for $t\in (0, \tau]$, the observed source distribution identifies $F_{k,P}$ and $p_{\boldsymbol{Z}\mid T,J}$. The target covariate distribution $Q_{\boldsymbol{Z}}$ is directly identifiable. Suppose that two distinct parameter values $\boldsymbol{\vartheta}\neq\widetilde{\boldsymbol{\vartheta}}$ induce the same distributions of the observed source data and target covariates. By Bayes' rule, for both $\boldsymbol{\vartheta}$ and $\widetilde{\boldsymbol{\vartheta}}$,
\begin{equation*}
q_{\boldsymbol{Z}\mid T,J}(\boldsymbol{z}\mid t,k;\boldsymbol{\vartheta})
=\frac{q_k(t\mid\boldsymbol{z};\boldsymbol{\vartheta})q_{\boldsymbol{Z}}(\boldsymbol{z})}
{q_k(t;\boldsymbol{\vartheta})}.
\end{equation*}
Since $\boldsymbol{\vartheta}$ and $\widetilde{\boldsymbol{\vartheta}}$ induce the same observed source distribution, the corresponding conditional covariate distributions $p_{\boldsymbol{Z}\mid T,J}$ are the same. Under label shift, $q_{\boldsymbol{Z}\mid T,J}=p_{\boldsymbol{Z}\mid T,J}$, so the conditional target covariate distributions under the two parameter values are also the same. Since the target covariate density $q_{\boldsymbol{Z}}$ is also the same, we obtain
\begin{equation*}
\frac{q_k(t\mid\boldsymbol{z};\boldsymbol{\vartheta})}{q_k(t;\boldsymbol{\vartheta})}
=\frac{p_{\boldsymbol{Z}\mid T,J}(\boldsymbol{z}\mid t,k)}{q_{\boldsymbol{Z}}(\boldsymbol{z})}
=\frac{q_k(t\mid\boldsymbol{z};\widetilde{\boldsymbol{\vartheta}})}{q_k(t;\widetilde{\boldsymbol{\vartheta}})}.
\end{equation*}
Consequently, $q_k(t\mid\boldsymbol{z};\boldsymbol{\vartheta}) / q_k(t\mid\boldsymbol{z};\widetilde{\boldsymbol{\vartheta}}) = q_k(t;\boldsymbol{\vartheta}) / q_k(t;\widetilde{\boldsymbol{\vartheta}})$, 
where the right-hand side does not depend on $\boldsymbol{z}$. This contradicts the condition in Lemma~\ref{lem:cr-identifiability} for $\boldsymbol{\vartheta}\neq\widetilde{\boldsymbol{\vartheta}}$, establishing identifiability.

We now verify this condition for the PH and PO links. Let $\boldsymbol{\vartheta}$ and $\widetilde{\boldsymbol{\vartheta}}$ be any two distinct parameter values. Suppose that $q_k(t\mid\boldsymbol{z};\boldsymbol{\vartheta})/q_k(t\mid\boldsymbol{z};\widetilde{\boldsymbol{\vartheta}})$ is independent of $\boldsymbol{z}$ for every cause $k$ and time $t\in (0, \tau]$. Then $q_k(t\mid\boldsymbol{z};\boldsymbol{\vartheta})=H_k'(t)h_k(H_k(t)+\boldsymbol{\beta}_k^\top\boldsymbol{z})$ implies that $h_k(H_k(t)+\boldsymbol{\beta}_k^\top\boldsymbol{z})/h_k(\widetilde{H}_k(t)+\widetilde{\boldsymbol{\beta}}_k^\top\boldsymbol{z})$ is also independent of $\boldsymbol{z}$. Taking second-order partial derivatives with respect to $\boldsymbol{z}$ gives
\begin{equation}\label{eq:a1}
\begin{aligned}
&\frac{\partial^2}{\partial\boldsymbol{z}\,\partial\boldsymbol{z}^\top}
\log\!\left(
\frac{h_k(H_k(t)+\boldsymbol{\beta}_k^\top\boldsymbol{z})}
{h_k(\widetilde{H}_k(t)+\widetilde{\boldsymbol{\beta}}_k^\top\boldsymbol{z})}
\right)\\
&\quad=(\log h_k)''(H_k(t)+\boldsymbol{\beta}_k^\top\boldsymbol{z})\boldsymbol{\beta}_k\boldsymbol{\beta}_k^\top-(\log h_k)''(\widetilde{H}_k(t)+\widetilde{\boldsymbol{\beta}}_k^\top\boldsymbol{z})\widetilde{\boldsymbol{\beta}}_k\widetilde{\boldsymbol{\beta}}_k^\top
=\boldsymbol{0}.
\end{aligned}
\end{equation}
For both links, $(\log h_k)''<0$. Equation \eqref{eq:a1} implies that the matrices $\boldsymbol{\beta}_k\boldsymbol{\beta}_k^\top$ and $\widetilde{\boldsymbol{\beta}}_k\widetilde{\boldsymbol{\beta}}_k^\top$ have the same range. Since $\boldsymbol{\beta}_k\neq\boldsymbol{0}$, both matrices have rank one, and $\boldsymbol{\beta}_k=c\widetilde{\boldsymbol{\beta}}_k$ for some constant $c\neq0$.

For the PH link, $h_k(s)=\exp(s)\exp(-\exp(s))$ and $(\log h_k)''(s)=-\exp(s)$. Substituting $\boldsymbol{\beta}_k=c\widetilde{\boldsymbol{\beta}}_k$ into \eqref{eq:a1} and taking logarithms gives
\begin{equation*}
2\log|c|+H_k(t)+c\widetilde{\boldsymbol{\beta}}_k^\top\boldsymbol{z}
=\widetilde{H}_k(t)+\widetilde{\boldsymbol{\beta}}_k^\top\boldsymbol{z}.
\end{equation*}
Since $\widetilde{\boldsymbol{\beta}}_k\neq\boldsymbol{0}$ and the covariate support contains an open set, comparing the coefficients of $\boldsymbol{z}$ yields $c=1$, and hence $H_k=\widetilde{H}_k$. For the PO link, $h_k(s)=\exp(s)/(1+\exp(s))^2$ and $(\log h_k)''(s)=-2h_k(s)$. Thus $c^2h_k(H_k(t)+c\widetilde{\boldsymbol{\beta}}_k^\top\boldsymbol{z})=h_k(\widetilde{H}_k(t)+\widetilde{\boldsymbol{\beta}}_k^\top\boldsymbol{z})$. By real analyticity of $h_k$, this equality extends to all real values of $\widetilde{\boldsymbol{\beta}}_k^\top\boldsymbol{z}$. Using $h_k(s)\sim \exp(-s)$ as $s\to\infty$ and $h_k(s)\sim \exp(s)$ as $s\to-\infty$, comparison of the exponential decay rates as $\widetilde{\boldsymbol{\beta}}_k^\top\boldsymbol{z}\to\infty$ gives $|c|=1$. Thus, $H_k=\widetilde{H}_k$ when $c=1$ and $H_k=-\widetilde{H}_k$ when $c=-1$. The latter contradicts the strict monotonicity of both transformation functions. For either link, we obtain $\boldsymbol{\beta}_k=\widetilde{\boldsymbol{\beta}}_k$ and $H_k=\widetilde{H}_k$.

Since $k$ was arbitrary, $\boldsymbol{\vartheta}=\widetilde{\boldsymbol{\vartheta}}$, contradicting the assumption that the two parameter values are distinct. Thus, the ratio condition in Lemma~\ref{lem:cr-identifiability} holds, establishing identifiability for PH and PO links. \qed

\subsection{Proof of Theorem~\ref{th:cr-consistency-rate}}

Let $\boldsymbol{F}_P=(F_{1,P},\ldots,F_{K,P})$,
$\widehat{\boldsymbol{F}}_P=(\widehat{F}_{1,P},\ldots,\widehat{F}_{K,P})$,
and $S_P(t)=1-\sum_k F_{k,P}(t)$.
Let $\psi_k(u)$ denote the derivative of the extension in {\it C3}, so that $h_k(s)=\exp(s)\psi_k(\exp(s))$. Define $\tilde{h}_k(v,\boldsymbol{\beta}_k,\boldsymbol{z})=\exp(\boldsymbol{\beta}_k^\top\boldsymbol{z})\psi_k(v\exp(\boldsymbol{\beta}_k^\top\boldsymbol{z}))$ and $\widetilde{D}_k(t)=\int\tilde{h}_k(\Lambda_k(t),\boldsymbol{\beta}_k,\boldsymbol{z})\,\mathrm{d}Q_{\boldsymbol{Z}}(\boldsymbol{z})$, with $\Lambda_k=\exp(H_k)$. Then
\begin{align*}
R_k(t,\boldsymbol{z})=\frac{\tilde{h}_k(\Lambda_k(t),\boldsymbol{\beta}_k,\boldsymbol{z})}{\widetilde{D}_k(t)},\quad A(x,\boldsymbol{z})=\sum_k\int_{(x,\tau]}R_k(t,\boldsymbol{z})\,\mathrm{d}F_{k,P}(t),
\end{align*}
so that $R_k$ extends continuously to $\Lambda_k(t)=0$.

A subscript $0$ denotes evaluation at $\boldsymbol{\vartheta}_0$. When the distribution arguments differ from $(\boldsymbol{F}_P,Q_{\boldsymbol{Z}})$, they are displayed explicitly. After omitting terms independent of $\boldsymbol{\vartheta}$, the log-likelihood contribution of a source observation $O$ is
\begin{equation*}
m_{\boldsymbol{\vartheta}}(O;\boldsymbol{F}_P,Q_{\boldsymbol{Z}})
=\mathbbm{1}(D>0)\log R_D(X,\boldsymbol{Z})+\mathbbm{1}(D=0)\log(A(X,\boldsymbol{Z})).
\end{equation*}
Let $\mathbb{P}_{n_P}f=n_P^{-1}\sum_i f(O_i)$. We consider the sieve maximizer $\widehat{\boldsymbol{\vartheta}}=(\widehat{\boldsymbol{\beta}},\widehat{\boldsymbol{H}})$ over the part of $\Theta_{K,n}$ satisfying the CIF constraint in \eqref{eq:cr-constrained-estimator}.

Take $M>\max_k H_{k0}(\tau)$. By {\it C1}, {\it C3}, and compactness of $\mathcal{B}_K$, $\tilde{h}_k$ is bounded above and away from zero on $[0, \exp(M)]\times\mathcal{B}_k\times\mathcal{Z}$, so there are constants $0<c<C<\infty$ such that $c\leq R_k(t,\boldsymbol{z})\leq C$ and $cS_P(x)\leq A(x,\boldsymbol{z})\leq CS_P(x)$. Consequently, $c/C\leq A(x,\boldsymbol{z};\boldsymbol{\vartheta})/A(x,\boldsymbol{z};\boldsymbol{\vartheta}_0)\leq C/c$ whenever $S_P(x)>0$. Moreover, $|R_k(t_2,\boldsymbol{z})-R_k(t_1,\boldsymbol{z})|\leq C|\Lambda_k(t_2)-\Lambda_k(t_1)|$ for all $t_1,t_2\in[0,\tau]$, uniformly over the parameter and covariate spaces. The boundedness and monotonicity of $\Lambda_k\in[0,\exp(M)]$ therefore give a uniform bound on the total variation of $R_k(\cdot,\boldsymbol{z})$. Under {\it C1}-{\it C3}, $|\log(R_k(t,\boldsymbol{z};\boldsymbol{\vartheta}))-\log (R_k(t,\boldsymbol{z};\widetilde{\boldsymbol{\vartheta}}))|\leq C[|\Lambda_k(t)-\widetilde{\Lambda}_k(t)|+\|\boldsymbol{\beta}-\widetilde{\boldsymbol{\beta}}\|]$.
Similarly, Cauchy-Schwarz and the bounds on $A$ give
\begin{equation*}
\begin{aligned}
&|\log(A(x,\boldsymbol{z};\boldsymbol{\vartheta}))-\log(A(x,\boldsymbol{z};\widetilde{\boldsymbol{\vartheta}}))|^2\\
&\qquad\leq\frac{C}{S_P(x)}\sum_k\int_{(x,\tau]}|\Lambda_k(t)-\widetilde{\Lambda}_k(t)|^2\,\mathrm{d}F_{k,P}(t)
+C\|\boldsymbol{\beta}-\widetilde{\boldsymbol{\beta}}\|^2.
\end{aligned}
\end{equation*}
Integrating these bounds gives $\|m_{\boldsymbol{\vartheta}}-m_{\widetilde{\boldsymbol{\vartheta}}}\|_{L_2(\mathsf{P}_O)}\leq Cd_K(\boldsymbol{\vartheta},\widetilde{\boldsymbol{\vartheta}})$.

By Helly's selection lemma, the closure of the feasible sieves is compact in $d_K$, and {\it C4} extends to it by continuity. Equality of the population criteria implies $R_k=R_{k0}$ almost everywhere by the Kullback--Leibler inequality and $G_C(\tau)>0$. A positive $\Lambda_k(0+)$ would force $h_k(s)\propto \exp(s)$ for sufficiently negative $s$, allowing a small baseline perturbation with unchanged criterion, contrary to {\it C4}. With zero limits, the exponential tilts identify $\boldsymbol{\beta}$ by {\it C1} and {\it C3}. Any remaining baseline difference can be restricted to an arbitrarily short interval while preserving feasibility and the criterion, again contradicting {\it C4}. Continuity and compactness therefore give, for every $\epsilon>0$,
$\inf_{d_K(\boldsymbol{\vartheta},\boldsymbol{\vartheta}_0)\geq\epsilon}
\mathsf{P}_O[m_{\boldsymbol{\vartheta}_0}-m_{\boldsymbol{\vartheta}}]>0$.

Fix an integer $j_0\geq d+1$. On the graded partition, approximate $H_{k0}$ by the local quasi-interpolant of \citet[Theorem~5.2]{LycheSchumaker1975} for $r>j_0$ and set the first $j_0$ coefficients to the $(j_0+1)$st. Shift all coefficients to match $H_{k0n}(\tau)=H_{k0}(\tau)$. The resulting $\boldsymbol{\vartheta}_{0n}=(\boldsymbol{\beta}_0,\boldsymbol{H}_{0n})$ is feasible, with ordered coefficients, adjacent differences at least $c/r$ for $r>j_0$, and minimum coefficient at least $-C\log(M_n)$. The bound $\|\Lambda_{k0n}-\Lambda_{k0}\|_\infty=O(M_n^{-s})$ gives $d_K(\boldsymbol{\vartheta}_{0n},\boldsymbol{\vartheta}_0)=O(M_n^{-s})$. The observed density ratio is uniformly $1+O(M_n^{-s})$, and, since both densities integrate to one, we obtain $\mathsf{P}_O[m_{\boldsymbol{\vartheta}_0}-m_{\boldsymbol{\vartheta}_{0n}}]\leq CM_n^{-2s}$.

Following the calculations in \citet{ShenWong1994} and \citet{Shen1997}, using $|\Lambda_{k,n}-\widetilde{\Lambda}_{k,n}|\leq \exp(M) \max_r|\varphi_{kr}-\widetilde{\varphi}_{kr}|$ on $[-L_n,M]^{m_{kn}}$, we obtain $\log(N_{[]}(\epsilon,\allowbreak\mathcal{M}_{K,n}, L_2(\mathsf{P}_O)))\leq CM_n\allowbreak\log(CL_n/\epsilon)$, where $\mathcal{M}_{K,n}=\{m_{\boldsymbol{\vartheta}}-m_{\boldsymbol{\vartheta}_0}:\boldsymbol{\vartheta}\in\Theta_{K,n}\}$. The preceding bounds on $R_k$ and $A(\boldsymbol{\vartheta})/A(\boldsymbol{\vartheta}_0)$ imply that $\mathcal{M}_{K,n}$ is uniformly bounded by a fixed constant $B$. By Lemma~3.4.2 of \citet{vanDerVaartWellner1996} with $\log (L_n)=a\log(n_0)$, we obtain
\begin{equation*}
\begin{aligned}
&\mathsf{E}\sup_{\boldsymbol{\vartheta}\in\Theta_{K,n}}
\left|\sqrt{n_P}(\mathbb{P}_{n_P}-\mathsf{P}_O)(m_{\boldsymbol{\vartheta}}-m_{\boldsymbol{\vartheta}_0})\right|\\
&\qquad\leq C J_{[]}(B,\mathcal{M}_{K,n},L_2(\mathsf{P}_O))
\left[1+\frac{J_{[]}(B,\mathcal{M}_{K,n},L_2(\mathsf{P}_O))}{\sqrt{n_P}}\right]\\
&\qquad\leq C\left(\sqrt{M_n\log(n_0)}+\frac{M_n\log(n_0)}{\sqrt{n_P}}\right),
\end{aligned}
\end{equation*}
where $J_{[]}(B,\mathcal{M}_{K,n},L_2(\mathsf{P}_O))=\int_0^B[1+\log(N_{[]}(\epsilon,\mathcal{M}_{K,n},L_2(\mathsf{P}_O)))]^{1/2}\,\mathrm{d}\epsilon\leq C\sqrt{M_n\log(n_0)}$. Under {\it C5}, it follows that $\sup_{\boldsymbol{\vartheta}\in\Theta_{K,n}}|(\mathbb{P}_{n_P}-\mathsf{P}_O)(m_{\boldsymbol{\vartheta}}-m_{\boldsymbol{\vartheta}_0})|=o_p(1)$.

For the source distribution, Theorem~IV.4.1 of \citet{Andersen1993} and monotonicity of the CIFs give $\max_k\|\widehat{F}_{k,P}-F_{k,P}\|_\infty=o_p(1)$. Let $\widehat{\widetilde{D}}_k(t)=n_Q^{-1}\sum_{j=1}^{n_Q}\tilde{h}_k(\Lambda_k(t),\boldsymbol{\beta}_k,\boldsymbol{Z}_j^Q)$. For the target distribution, boundedness and Lipschitz continuity of $\tilde{h}_k(v,\boldsymbol{\beta}_k,\boldsymbol{z})$ in $(v,\boldsymbol{\beta}_k)$ on $[0,\exp(M)]\times\mathcal{B}_k$ give $\sup_{k,t,\boldsymbol{\vartheta}}|\widehat{\widetilde{D}}_k(t)-\widetilde{D}_k(t)|=O_p(n_Q^{-1/2})$. Together with consistency of $\widehat{\boldsymbol{F}}_P$ and the uniformly bounded variation of $R_k(\cdot,\boldsymbol{z})$, this yields $\sup_{\boldsymbol{\vartheta},x,\boldsymbol{z}}|\widehat{A}(x,\boldsymbol{z})-A(x,\boldsymbol{z})|=o_p(1)$, where $\widehat{A}$ denotes $A$ with both distributions replaced by their estimates.

Let $\mathcal{E}_n$ be the event that $\sum_k\widehat{F}_{k,P}((X_i,\tau])>0$ for every censored observation, and let $P_C$ denote the source censoring distribution. Since $\mathsf{P}_P(X>x,D>0)\allowbreak=\sum_k\int_{(x,\tau]}G_C(t)\,\mathrm{d}F_{k,P}(t)\allowbreak\geq G_C(\tau)S_P(x)$, independence of the source observations gives
\begin{equation*}
\mathsf{P}(\mathcal{E}_n^c)\leq n_P\int_{[0,\tau)}S_P(x)[1-G_C(\tau)S_P(x)]^{n_P-1}\,\mathrm{d}P_C(x)\to 0.
\end{equation*}
The convergence follows by dominated convergence, since the integrand tends to zero and is bounded by $G_C(\tau)^{-1}$.

The bounds on $\tilde{h}_k$ also give $c\leq\widehat{R}_k(t,\boldsymbol{z})\leq C$, where $\widehat{R}_k$ denotes $R_k$ with $Q_{\boldsymbol{Z}}$ replaced by $\widehat{Q}_{\boldsymbol{Z}}$. Thus, on $\mathcal{E}_n$, for every censored observation,
\begin{equation*}
\frac{c}{C}\leq\frac{\widehat{A}(X_i,\boldsymbol{Z}_i;\boldsymbol{\vartheta})}{\widehat{A}(X_i,\boldsymbol{Z}_i;\boldsymbol{\vartheta}_0)}\leq\frac{C}{c}.
\end{equation*}
Together with the bound on $\widehat{R}_k$, this inequality gives a uniform bound on the empirical log-likelihood contrasts on $\mathcal{E}_n$. For each fixed $\epsilon>0$, the preceding uniform convergence results and $A\geq c\epsilon$ on $\{S_P(X)\geq\epsilon\}$ imply
\begin{equation*}
\begin{aligned}
&\sup_{\boldsymbol{\vartheta}\in\Theta_{K,n}}\left|\mathbb{P}_{n_P}\left[
 m_{\boldsymbol{\vartheta}}(\widehat{\boldsymbol{F}}_P,\widehat{Q}_{\boldsymbol{Z}})
-m_{\boldsymbol{\vartheta}_0}(\widehat{\boldsymbol{F}}_P,\widehat{Q}_{\boldsymbol{Z}})
-m_{\boldsymbol{\vartheta}}+m_{\boldsymbol{\vartheta}_0}\right]\right|\\
&\qquad\leq o_p(1)+C\mathbb{P}_{n_P}[\mathbbm{1}(D=0)\mathbbm{1}(S_P(X)<\epsilon)]\\
&\qquad=C \mathsf{P}_O\{D=0,S_P(X)<\epsilon\}+o_p(1)\leq C\epsilon+o_p(1),
\end{aligned}
\end{equation*}
where $\mathsf{P}_O\{D=0,S_P(X)<\epsilon\}=\int_{\{S_P(x)<\epsilon\}}S_P(x)\,\mathrm{d}P_C(x)\leq\epsilon$. Letting $\epsilon\downarrow0$ and combining this with the preceding empirical bound gives
\begin{equation*}
\sup_{\boldsymbol{\vartheta}\in\Theta_{K,n}}\left|
\mathbb{P}_{n_P}[m_{\boldsymbol{\vartheta}}(\widehat{\boldsymbol{F}}_P,\widehat{Q}_{\boldsymbol{Z}})
-m_{\boldsymbol{\vartheta}_0}(\widehat{\boldsymbol{F}}_P,\widehat{Q}_{\boldsymbol{Z}})]
-\mathsf{P}_O[m_{\boldsymbol{\vartheta}}-m_{\boldsymbol{\vartheta}_0}]
\right|=o_p(1).
\end{equation*}
Maximization and comparison with $\boldsymbol{\vartheta}_{0n}$ give $\mathsf{P}_O[m_{\boldsymbol{\vartheta}_0}-m_{\widehat{\boldsymbol{\vartheta}}}]=o_p(1)$. The strict separation of the population criterion therefore implies $d_K(\widehat{\boldsymbol{\vartheta}},\boldsymbol{\vartheta}_0)\xrightarrow{p}0$.

We next derive the convergence rate by bounding the empirical and plug-in errors in a neighborhood of $\boldsymbol{\vartheta}_0$. For $\delta\geq CM_n^{-s}$, let $\mathcal{M}_{K,n}(\delta)=\{m_{\boldsymbol{\vartheta}}-m_{\boldsymbol{\vartheta}_{0n}}:d_K(\boldsymbol{\vartheta},\boldsymbol{\vartheta}_0)\leq\delta,\boldsymbol{\vartheta}\in\Theta_{K,n}\}$. Following the calculations in \citet{ShenWong1994} and \citet{Shen1997} and using the preceding likelihood bounds, we obtain
\begin{equation}\label{eq:cr-bracketing-integral}
\begin{aligned}
\log(N_{[]}(\epsilon,\mathcal{M}_{K,n}(\delta),L_2(\mathsf{P}_O)))
&\leq CM_n\log(CL_n/\epsilon),\\
J_{[]}(C(\delta+M_n^{-s}),\mathcal{M}_{K,n}(\delta),L_2(\mathsf{P}_O))
&\leq C\sqrt{M_n\log(n_0)}(\delta+M_n^{-s}).
\end{aligned}
\end{equation}
By Lemma~3.4.2 of \citet{vanDerVaartWellner1996} with $\log(L_n)=a\log(n_0)$, the expected empirical supremum is bounded by $C[\sqrt{M_n\log(n_0)/n_P}(\delta+M_n^{-s})+M_n\log(n_0)/n_P]$.

Let $r_n=M_n^{-s}+\sqrt{M_n\log(n_0)/n_0}$, and let $Z_n$ and $\gamma_n$ be as in Lemma~\ref{lem:cr-plugin} in Appendix~\ref{app:Lemmas}. By consistency, {\it C4} applies to $\widehat{\boldsymbol{\vartheta}}$ with probability tending to one. Maximization, the spline approximation, and Lemma~\ref{lem:cr-plugin} give
\begin{equation*}
c_0d_K^2(\widehat{\boldsymbol{\vartheta}},\boldsymbol{\vartheta}_0)
\leq |Z_n(\widehat{\boldsymbol{\vartheta}})|+CM_n^{-2s}+O_p(\gamma_n).
\end{equation*}
Since $r_n^2\geq c(n_0/\log(n_0))^{-2s/(2s+1)}$, $\gamma_n=o(r_n^2)$. The local expected supremum bound satisfies
$\mathsf{E}\sup_{d_K(\boldsymbol{\vartheta},\boldsymbol{\vartheta}_0)\leq\delta}|Z_n(\boldsymbol{\vartheta})|\leq C(r_n\delta+r_n^2)$.
Applying Theorem~3.4.1 of \citet{vanDerVaartWellner1996} to the preceding basic inequality, with the uniform $o_p(r_n^2)$ remainder, gives
$d_K(\widehat{\boldsymbol{\vartheta}},\boldsymbol{\vartheta}_0)=O_p(M_n^{-s}+\sqrt{M_n\log(n_0)/n_0})$. \qed
\subsection{Proof of Theorem~\ref{th:cr-normality}}\label{app:cr-normality}

Let $\boldsymbol{v}=(\boldsymbol{b},\boldsymbol{\alpha})$, where $\boldsymbol{b}=(\boldsymbol{b}_1^\top,\ldots,\boldsymbol{b}_K^\top)^\top$, $\boldsymbol{\alpha}=(\alpha_1(\cdot),\ldots,\alpha_K(\cdot))$, and $\|\boldsymbol{v}\|_{\mathcal{V}}=\|\boldsymbol{b}\|+\sum_k\|\Lambda_{k0}(\cdot)\alpha_k(\cdot)\|_{L_2(F_{k,P})}$. A subscript $0$ denotes evaluation at $\boldsymbol{\vartheta}_0$. Write $\eta_{k0}(t,\boldsymbol{z})=H_{k0}(t)+\boldsymbol{\beta}_{k0}^\top\boldsymbol{z}$ and $D_{k0}(t)=\int h_k(\eta_{k0}(t,\boldsymbol{u}))\,\mathrm{d}Q_{\boldsymbol{Z}}(\boldsymbol{u})$. Differentiating the event contribution gives
\begin{equation}\label{eq:cr-event-score}
\begin{aligned}
e_{k\boldsymbol{v}}(t,\boldsymbol{z})
&=\left.\frac{\mathrm{d}}{\mathrm{d}\epsilon}\log R_k(t,\boldsymbol{z};\boldsymbol{\vartheta}_0+\epsilon\boldsymbol{v},Q_{\boldsymbol{Z}})\right|_{\epsilon=0}\\
&=\frac{h_k'(\eta_{k0}(t,\boldsymbol{z}))}{h_k(\eta_{k0}(t,\boldsymbol{z}))}
[\alpha_k(t)+\boldsymbol{b}_k^\top\boldsymbol{z}]-\frac{\int h_k'(\eta_{k0}(t,\boldsymbol{u}))
[\alpha_k(t)+\boldsymbol{b}_k^\top \boldsymbol{u}]\,\mathrm{d}Q_{\boldsymbol{Z}}(\boldsymbol{u})}{D_{k0}(t)}.
\end{aligned}
\end{equation}
Under {\it C3} with $\psi_k$ defined in the proof of Theorem~\ref{th:cr-consistency-rate}, $(\log h_k)'(s)=1+\exp(s)\psi_k'(\exp(s))/\allowbreak \psi_k(\exp(s))$, so the constant $1$ cancels in the nuisance part of \eqref{eq:cr-event-score}, and $e_{k,(\boldsymbol{0},\boldsymbol{\alpha})}(t,\boldsymbol{z})$ depends on $\alpha_k(t)$ only through $\Lambda_{k0}(t)\alpha_k(t)$.

For the censored contribution, let $c_{\boldsymbol{v}}(x,\boldsymbol{z})=\left.\mathrm{d}\log(A(x,\boldsymbol{z};\boldsymbol{\vartheta}_0+\epsilon\boldsymbol{v}))/\mathrm{d}\epsilon\right|_{\epsilon=0}$. Then
\begin{equation*}
c_{\boldsymbol{v}}(x,\boldsymbol{z})
=\frac{\sum_k\int_{(x,\tau]}R_{k0}(t,\boldsymbol{z})e_{k\boldsymbol{v}}(t,\boldsymbol{z})\,\mathrm{d}F_{k,P}(t)}{A_0(x,\boldsymbol{z})}.
\end{equation*}
The score is $s_{\boldsymbol{v}}(O)=\dot{m}_{\boldsymbol{\vartheta}_0}(O;\boldsymbol{F}_P,Q_{\boldsymbol{Z}})[\boldsymbol{v}]=\mathbbm{1}(D>0)e_{D\boldsymbol{v}}(X,\boldsymbol{Z})+\mathbbm{1}(D=0)c_{\boldsymbol{v}}(X,\boldsymbol{Z})$. For another direction $\boldsymbol{w}$, let $\ddot{m}_{\boldsymbol{\vartheta}_0}[\boldsymbol{v},\boldsymbol{w}]$ denote the second directional derivative. At the true parameter, we have $\mathsf{P}_Os_{\boldsymbol{v}}=0$ and $\mathcal{I}_K(\boldsymbol{v},\boldsymbol{w})=-\mathsf{P}_O\ddot{m}_{\boldsymbol{\vartheta}_0}[\boldsymbol{v},\boldsymbol{w}]=\mathsf{P}_O(s_{\boldsymbol{v}}s_{\boldsymbol{w}})$.  
By {\it C1}-{\it C4} and {\it C7}, $2c_0\|\boldsymbol{v}\|_{\mathcal{V}}^2\leq\mathcal{I}_K(\boldsymbol{v},\boldsymbol{v})\leq C\|\boldsymbol{v}\|_{\mathcal{V}}^2$ for smooth directions, and the bounds extend to their completion. Let $\boldsymbol{e}_r$ denote the $Kp$-dimensional vector with its $r$th entry equal to $1$ and all other entries equal to $0$. By the Riesz representation theorem, as in the proof of Theorem 3 of \citet{Zhou2017}, there exists $\boldsymbol{\alpha}_r^*$ satisfying
\begin{equation}\label{eq:cr-least-favorable}
\mathcal{I}_K[(\boldsymbol{0},\boldsymbol{\alpha}_r^*),(\boldsymbol{0},\boldsymbol{\alpha})]
=-\mathcal{I}_K[(\boldsymbol{e}_r,\boldsymbol{0}),(\boldsymbol{0},\boldsymbol{\alpha})]
\end{equation}
for every nuisance direction $\boldsymbol{\alpha}$. Hence $\boldsymbol{v}_r^*=(\boldsymbol{e}_r,\boldsymbol{\alpha}_r^*)$ satisfies $\mathcal{I}_K[\boldsymbol{v}_r^*,(\boldsymbol{0},\boldsymbol{\alpha})]=0$, for $r=1,\ldots,Kp$. Set $\boldsymbol{s}_K^*=(s_{\boldsymbol{v}_1^*},\ldots,s_{\boldsymbol{v}_{Kp}^*})^\top$ and $\mathcal{I}_{\boldsymbol{\beta},K}=\mathsf{P}_O(\boldsymbol{s}_K^*\boldsymbol{s}_K^{*\top})$. Since $\boldsymbol{v}-\sum_rb_r\boldsymbol{v}_r^*$ is a nuisance direction,
\begin{equation}\label{eq:cr-projected-information}
\mathcal{I}_K(\boldsymbol{v}_r^*,\boldsymbol{v})
=\boldsymbol{e}_r^\top\mathcal{I}_{\boldsymbol{\beta},K}\boldsymbol{b},
\qquad \boldsymbol{b}^\top\mathcal{I}_{\boldsymbol{\beta},K}\boldsymbol{b}\geq2c_0\|\boldsymbol{b}\|^2.
\end{equation}

For a signed target perturbation $\nu_Q$ of total mass zero, such as $\delta_{\boldsymbol{z}}-Q_{\boldsymbol{Z}}$, with the model parameter fixed at $\boldsymbol{\vartheta}_0$, define
\begin{equation}\label{eq:cr-target-score-derivatives}
\begin{aligned}
R_{k\nu_Q}(t,\boldsymbol{z})
&=\left.\frac{\mathrm{d}}{\mathrm{d}\epsilon}
R_k(t,\boldsymbol{z};\boldsymbol{\vartheta}_0,Q_{\boldsymbol{Z}}+\epsilon\nu_Q)
\right|_{\epsilon=0}=-R_{k0}(t,\boldsymbol{z})
\int R_{k0}(t,\boldsymbol{u})\,\mathrm{d}\nu_Q(\boldsymbol{u}),\\
e_{k\boldsymbol{v},\nu_Q}(t,\boldsymbol{z})
&=\left.\frac{\mathrm{d}}{\mathrm{d}\epsilon}
e_{k\boldsymbol{v}}(t,\boldsymbol{z};Q_{\boldsymbol{Z}}+\epsilon\nu_Q)
\right|_{\epsilon=0}=-\int R_{k0}(t,\boldsymbol{u})
e_{k\boldsymbol{v}}(t,\boldsymbol{u})\,\mathrm{d}\nu_Q(\boldsymbol{u}),\\
c_{\boldsymbol{v},\nu_Q}(x,\boldsymbol{z})
&=\left.\frac{\mathrm{d}}{\mathrm{d}\epsilon}
c_{\boldsymbol{v}}(x,\boldsymbol{z};Q_{\boldsymbol{Z}}+\epsilon\nu_Q)
\right|_{\epsilon=0}\\
&=\frac{1}{A_0(x,\boldsymbol{z})}\sum_k\int_{(x,\tau]}\Bigl\{R_{k\nu_Q}(t,\boldsymbol{z})[e_{k\boldsymbol{v}}(t,\boldsymbol{z})-c_{\boldsymbol{v}}(x,\boldsymbol{z})]\\
&\qquad+R_{k0}(t,\boldsymbol{z})e_{k\boldsymbol{v},\nu_Q}(t,\boldsymbol{z})\Bigr\}\,\mathrm{d}F_{k,P}(t).
\end{aligned}
\end{equation}
For signed source perturbations $\boldsymbol{\nu}=(\nu_1,\ldots,\nu_K)$ and the target perturbation $\nu_Q$, define $\mathcal{A}_{P,K,r}[\boldsymbol{\nu}]=\mathsf{P}_O\partial_{\boldsymbol{F}}\dot{m}_{\boldsymbol{\vartheta}_0}[\boldsymbol{v}_r^*,\boldsymbol{\nu}]$ and $\mathcal{A}_{Q,K,r}[\nu_Q]=\mathsf{P}_O\partial_Q\dot{m}_{\boldsymbol{\vartheta}_0}[\boldsymbol{v}_r^*,\nu_Q]$. These derivatives are
\begin{equation*}
\begin{aligned}
\mathcal{A}_{P,K,r}[\boldsymbol{\nu}]
&=\mathsf{E}_{\mathsf{P}_O}\left\{\frac{\mathbbm{1}(D=0)}{A_0(X,\boldsymbol{Z})}
\sum_k\int_{(X,\tau]}R_{k0}(t,\boldsymbol{Z})[e_{k\boldsymbol{v}_r^*}(t,\boldsymbol{Z})-c_{\boldsymbol{v}_r^*}(X,\boldsymbol{Z})]\,\mathrm{d}\nu_k(t)\right\},\\
\mathcal{A}_{Q,K,r}[\nu_Q]
&=\mathsf{E}_{\mathsf{P}_O}[\mathbbm{1}(D>0)e_{D\boldsymbol{v}_r^*,\nu_Q}(X,\boldsymbol{Z})
+\mathbbm{1}(D=0)c_{\boldsymbol{v}_r^*,\nu_Q}(X,\boldsymbol{Z})].
\end{aligned}
\end{equation*}

Let $\eta_n=r_n^{2/3}$ and take a smooth cutoff $\chi$ equal to zero on $[0,1]$ and one on $[2,\infty)$. The same local quasi-interpolant applied to $\chi(t/\eta_n)\alpha_{r,k}^*(t)$ gives $\boldsymbol{v}_{r,n}^*=(\boldsymbol{e}_r,\boldsymbol{\alpha}_{r,n}^*)$ with $\|\boldsymbol{v}_{r,n}^*-\boldsymbol{v}_r^*\|_{\mathcal{V}}=O(\eta_n^{1/2}+M_n^{-s})$ and $\|\alpha_{r,k,n}^*\|_\infty+\operatorname{TV}(\alpha_{r,k,n}^*)=O(\eta_n^{-1})$. Write $S_n[\boldsymbol{v}]=\mathbb{P}_{n_P}\dot{m}_{\widehat{\boldsymbol{\vartheta}}}(O;\widehat{\boldsymbol{F}}_P,\widehat{Q}_{\boldsymbol{Z}})[\boldsymbol{v}]$. The coefficient increment bounds, endpoint consistency and {\it C7} ensure that $\widehat{\boldsymbol{\vartheta}}+\epsilon\{c_n(\boldsymbol{\vartheta}_{0n}-\widehat{\boldsymbol{\vartheta}})\pm\boldsymbol{v}_{r,n}^*\}$ is feasible with probability tending to one for sufficiently small $\epsilon\geq0$ and $c_n=C/\eta_n$ with $C$ sufficiently large. The one-sided score inequalities and the local empirical and plug-in bounds give $|S_n[\boldsymbol{v}_{r,n}^*]|\leq-c_nS_n[\boldsymbol{\vartheta}_{0n}-\widehat{\boldsymbol{\vartheta}}]=O_p[(1+\log (M_n))\eta_n^{-1}(r_n^2+\gamma_n)]$. By {\it C6}, this gives the approximate score equation used in \citet{ZhangHuaHuang2010}:
\begin{equation}\label{eq:cr-sieve-score-equation}
\mathbb{P}_{n_P}\dot{m}_{\widehat{\boldsymbol{\vartheta}}}(O;\widehat{\boldsymbol{F}}_P,\widehat{Q}_{\boldsymbol{Z}})[\boldsymbol{v}_{r,n}^*]=o_p(n^{-1/2}).
\end{equation}

Let $\widehat{U}_{K,n,r}(\boldsymbol{\vartheta}_0)=\mathbb{P}_{n_P}\dot{m}_{\boldsymbol{\vartheta}_0}(O;\widehat{\boldsymbol{F}}_P,\widehat{Q}_{\boldsymbol{Z}})[\boldsymbol{v}_r^*]$, and collect these components in $\widehat{\boldsymbol{U}}_{K,n}(\boldsymbol{\vartheta}_0)$. 
At $(\boldsymbol{F}_P,Q_{\boldsymbol{Z}})$, Conditions {\it C2}, {\it C3}, and {\it C6}, together with \eqref{eq:cr-event-score} and \eqref{eq:cr-target-score-derivatives}, give
\begin{equation}\label{eq:cr-score-local-bound}
\begin{aligned}
&\|\dot{m}_{\boldsymbol{\vartheta}}[\boldsymbol{v}_{r,n}^*]
-\dot{m}_{\widetilde{\boldsymbol{\vartheta}}}[\boldsymbol{v}_{r,n}^*]\|_{L_2(\mathsf{P}_O)}+\sum_k\|\mathsf{P}_O(\partial_{F_k}\dot{m}_{\boldsymbol{\vartheta}}-\partial_{F_k}\dot{m}_{\widetilde{\boldsymbol{\vartheta}}})
[\boldsymbol{v}_{r,n}^*,\delta_t]\|_{L_2(F_{k,P})}\\
&\quad+\|\mathsf{P}_O(\partial_Q\dot{m}_{\boldsymbol{\vartheta}}-\partial_Q\dot{m}_{\widetilde{\boldsymbol{\vartheta}}})
[\boldsymbol{v}_{r,n}^*,\delta_{\boldsymbol{z}}-Q_{\boldsymbol{Z}}]\|_{L_2(Q_{\boldsymbol{Z}})}
\leq C\eta_n^{-1}d_K(\boldsymbol{\vartheta},\widetilde{\boldsymbol{\vartheta}}).
\end{aligned}
\end{equation}
Write $\widehat{\Lambda}_k=\exp(\widehat{H}_k)$. For $\boldsymbol{\Delta}_n=(\widehat{\boldsymbol{\beta}}-\boldsymbol{\beta}_0,((\widehat{\Lambda}_k-\Lambda_{k0})/\Lambda_{k0})_{k=1}^K)$, with quotients taken for $t>0$, the density ratio expansion in $(\boldsymbol{\beta},\boldsymbol{\Lambda})$ has linear term $s_{\boldsymbol{\Delta}_n}$ and $L_1(\mathsf{P}_O)$ remainder $O_p(r_n^2)$. The score identity under the fitted parameter and \eqref{eq:cr-score-local-bound} give $\mathsf{P}_O\dot{m}_{\widehat{\boldsymbol{\vartheta}}}[\boldsymbol{v}_{r,n}^*]=-\mathcal{I}_K(\boldsymbol{v}_{r,n}^*,\boldsymbol{\Delta}_n)+O_p(\eta_n^{-1}r_n^2)$.
The normalized score $\eta_n\dot{m}_{\boldsymbol{\vartheta}}[\boldsymbol{v}_{r,n}^*]$ has integrands uniformly bounded in supremum norm and total variation. Applying the proof of Lemma~\ref{lem:cr-plugin} with \eqref{eq:cr-score-local-bound} and \eqref{eq:cr-bracketing-integral}, and using \eqref{eq:cr-sieve-score-equation}, gives a remainder of $O_p[(1+\log (M_n))(r_n^{4/3}+r_n^{-2/3}\gamma_n)]=o_p(n^{-1/2})$ under {\it C6}.
At the truth, $\Lambda_{k0}(\alpha_{r,k,n}^*-\alpha_{r,k}^*)$ has uniformly bounded supremum norm and total variation, and the source and target linear terms have second moments bounded by $C\|\boldsymbol{v}_{r,n}^*-\boldsymbol{v}_r^*\|_{\mathcal{V}}^2$. Together with continuity of $\mathcal{I}_K$, these bounds give a direction replacement error of $O_p[(r_n^{1/3}+M_n^{-s})(r_n+n_0^{-1/2})+\gamma_n]=o_p(n^{-1/2})$. Equation~\eqref{eq:cr-projected-information} then yields
\begin{equation}\label{eq:cr-regression-score}
\begin{aligned}
0
&=\widehat{U}_{K,n,r}(\boldsymbol{\vartheta}_0)
-\mathcal{I}_K(\boldsymbol{v}_r^*,\boldsymbol{\Delta}_n)+o_p(n^{-1/2})\\
&=\widehat{U}_{K,n,r}(\boldsymbol{\vartheta}_0)
-\boldsymbol{e}_r^\top\mathcal{I}_{\boldsymbol{\beta},K}(\widehat{\boldsymbol{\beta}}-\boldsymbol{\beta}_0)+o_p(n^{-1/2}).
\end{aligned}
\end{equation}
Write $\mathbb{K}_k(O;t)=\mathcal{K}_{k,\mathbbm{1}(\cdot\leq t)}(O)$ for the cause-$k$ influence function in \eqref{eq:cr-AJ-integral-IF} in Appendix~\ref{app:Lemmas}. In $\mathcal{A}_{P,K,r}$, integration against the censored density cancels $A_0^{-1}$. Under {\it C2}, {\it C3}, and {\it C6}, $\Lambda_{k0}\alpha_{r,k}^*\in C^s([0, \tau])$ ensures that $e_{k\boldsymbol{v}_r^*}$ and hence the resulting time integrands are bounded and of bounded variation on $[0,\tau]$, so Lemma~\ref{lem:cr-AJ-uniform} applies. The target integrands are also bounded. Stacking the $Kp$ component derivatives gives the vector operators $\mathcal{A}_{P,K}$ and $\mathcal{A}_{Q,K}$. Define
\begin{equation*}
\begin{aligned}
\boldsymbol{\psi}_{P,K}(O)
&=\boldsymbol{s}_K^*(O)+\mathcal{A}_{P,K}[(\mathbb{K}_1(O;\cdot),\ldots,\mathbb{K}_K(O;\cdot))],\\
\boldsymbol{\psi}_{Q,K}(\boldsymbol{z})
&=\mathcal{A}_{Q,K}[\delta_{\boldsymbol{z}}-Q_{\boldsymbol{Z}}].
\end{aligned}
\end{equation*}
Both influence functions have mean zero and finite second moments by the moment bound preceding Lemma~\ref{lem:cr-AJ-uniform} and the boundedness of the target integrands.

For a fixed direction $\boldsymbol{v}_r^*$, let hats denote replacement of $\boldsymbol{F}_P$ by $\widehat{\boldsymbol{F}}_P$ at fixed $Q_{\boldsymbol{Z}}$. The source ratio satisfies
\begin{equation*}
\widehat{c}_{\boldsymbol{v}_r^*}-c_{\boldsymbol{v}_r^*}
-\partial_{\boldsymbol{F}}c_{\boldsymbol{v}_r^*}[\widehat{\boldsymbol{F}}_P-\boldsymbol{F}_P]
=-\frac{\widehat{A}_0-A_0}{A_0}
(\widehat{c}_{\boldsymbol{v}_r^*}-c_{\boldsymbol{v}_r^*}).
\end{equation*}
Boundedness of the censored scores allows the relative squared-error bounds in the proof of Lemma~\ref{lem:cr-plugin} to control the nonlinear remainder by $O_p(\gamma_n)$. For these finitely many fixed directions, the centered cross terms have order $O_p[n_P^{-1}+(n_Pn_Q)^{-1/2}]$. The raw source score kernel has zero diagonal, and centering contributes $O_p(n_P^{-1})$. Including the uniform Aalen-Johansen remainder from Lemma~\ref{lem:cr-AJ-uniform} and using $\sqrt{n}\gamma_n\to0$, expansion in the distribution arguments, as in the proof of Lemma 3.3 of \citet{Zong2026}, gives
\begin{equation}\label{eq:cr-score-linear}
\begin{aligned}
\widehat{\boldsymbol{U}}_{K,n}(\boldsymbol{\vartheta}_0)
={}&\mathbb{P}_{n_P}\boldsymbol{s}_K^*
+\mathcal{A}_{P,K}[\widehat{\boldsymbol{F}}_P-\boldsymbol{F}_P]
+\mathcal{A}_{Q,K}[\widehat{Q}_{\boldsymbol{Z}}-Q_{\boldsymbol{Z}}]+o_p(n^{-1/2})\\
={}&\frac{1}{n_P}\sum_i\boldsymbol{\psi}_{P,K}(O_i)
+\frac{1}{n_Q}\sum_j\boldsymbol{\psi}_{Q,K}(\boldsymbol{Z}_j^Q)+o_p(n^{-1/2}).
\end{aligned}
\end{equation}
The second equality follows from Lemma~\ref{lem:cr-AJ-uniform} and the empirical representation of the target covariate distribution.

Substituting \eqref{eq:cr-score-linear} into \eqref{eq:cr-regression-score} gives
\begin{equation*}
\widehat{\boldsymbol{\beta}}-\boldsymbol{\beta}_0
=\mathcal{I}_{\boldsymbol{\beta},K}^{-1}
\left[\frac{1}{n_P}\sum_i\boldsymbol{\psi}_{P,K}(O_i)
+\frac{1}{n_Q}\sum_j\boldsymbol{\psi}_{Q,K}(\boldsymbol{Z}_j^Q)\right]+o_p(n^{-1/2}).
\end{equation*}
The two sums are independent, centered, and have finite second moments. The multivariate central limit theorem and $n_P/n\to\rho$ give $\sqrt{n}(\widehat{\boldsymbol{\beta}}-\boldsymbol{\beta}_0)\xrightarrow{d}N(\boldsymbol{0},\Sigma_{\boldsymbol{\beta},K})$, where
\begin{equation*}
\Sigma_{\boldsymbol{\beta},K}
=\mathcal{I}_{\boldsymbol{\beta},K}^{-1}
\left[\rho^{-1}\operatorname{Var}_{\mathsf{P}_O}(\boldsymbol{\psi}_{P,K}(O))
+(1-\rho)^{-1}\operatorname{Var}_{Q_{\boldsymbol{Z}}}(\boldsymbol{\psi}_{Q,K}(\boldsymbol{Z}^Q))\right]
(\mathcal{I}_{\boldsymbol{\beta},K}^{-1})^\top.
\end{equation*}
\qed

\subsection{Lemmas} \label{app:Lemmas}

Let $y(u)=\mathsf{P}_P(X\geq u)=S_P(u)G_C(u)$ for $u\in[0,\tau]$ and $\Lambda_C(u)=\int_{(0,u]}G_C(v)^{-1}\,\mathrm{d}P_C(v)$. Define $M_C(u)=\mathbbm{1}(X\leq u,D=0)-\int_0^u\mathbbm{1}(X\geq v)\,\mathrm{d}\Lambda_C(v)$. For a fixed cause $k$, let $\phi$ be a function of bounded variation on $[0, \tau]$, and let $\mathcal{K}_{k,\phi}(O)$ denote the influence function of $\int_{(0,\tau]}\phi\,\mathrm{d}\widehat{F}_{k,P}$ evaluated at a source observation $O$. Following the calculations of \citet{Lin1997} and Section~IV.4.1.2 of \citet{Andersen1993}, we obtain 
\begin{equation}\label{eq:cr-AJ-integral-IF}
\begin{aligned}
\mathcal{K}_{k,\phi}(O)
={}&\frac{\mathbbm{1}(D=k)\phi(X)}{G_C(X-)}-\int_{(0,\tau]}\phi(t)\,\mathrm{d}F_{k,P}(t)\\
&+\int_{[0,\tau)}\left[\int_{(u,\tau]}\phi(t)\,\mathrm{d}F_{k,P}(t)\right]\frac{\mathrm{d}M_C(u)}{y(u)}.
\end{aligned}
\end{equation}
Since $F_{k,P}((u,\tau])\leq S_P(u)$, we have $\mathsf{E}[\mathcal{K}_{k,\phi}(O)]=0$ and $\mathsf{E}[\mathcal{K}_{k,\phi}(O)^2]\leq C\|\phi\|_{L_2(F_{k,P})}^2$.

\begin{lemma}\label{lem:cr-AJ-uniform}
Under the conditions of Theorem~\ref{th:cr-consistency-rate},
\begin{equation*}
\max_k\sup_{\|\phi\|_\infty+\operatorname{TV}(\phi)\leq1}
\left|\int_{(0,\tau]}\phi\,\mathrm{d}(\widehat{F}_{k,P}-F_{k,P})
-\frac{1}{n_P}\sum_{i=1}^{n_P}\mathcal{K}_{k,\phi}(O_i)\right|
=O_p\left(\frac{\log(n_P)}{n_P}\right),
\end{equation*}
where $\operatorname{TV}(\phi)=\sup_{m\geq1,\,0=t_0<\cdots<t_m=\tau}\sum_{j=1}^{m}|\phi(t_j)-\phi(t_{j-1})|$ is the total variation of $\phi$ on $[0, \tau]$.
\end{lemma}

\noindent\textbf{Proof of Lemma~\ref{lem:cr-AJ-uniform}.}
Let $\mathcal{R}_{k,n}(t)=\widehat{F}_{k,P}(t)-F_{k,P}(t)-\mathbb{P}_{n_P}\mathcal{K}_{k,\mathbbm{1}(\cdot\leq t)}$ for $t\in[0,\tau]$. For each $k$, integration by parts bounds the supremum over $\phi$ by $2\sup_{t\in[0, \tau]}|\mathcal{R}_{k,n}(t)|$. Let $\overline{Y}(u)=n_P^{-1}\sum_i\mathbbm{1}(X_i\geq u)$, let $\overline{M}_k$ denote the average cause-$k$ counting process martingale, and set $\overline{M}=\sum_k\overline{M}_k$. Let $\widehat{S}_P(t)=1-\sum_k\widehat{F}_{k,P}(t)$, which equals the Kaplan-Meier estimator obtained by treating all failure causes as events \citep{Andersen1993}.

Choose $\tau_n$ such that $S_P(\tau_n)=n_P^{-1}\log(n_P)$. For $\beta\in(0,1)$, stop the processes when $\widehat{S}_P/S_P>\beta^{-1}$ or $\overline{Y}<\beta y$, or at the largest observation, and denote this time by $\sigma_\beta$. Lemmas~2.6 and 2.7 of \citet{Gill1983} and $G_C(\tau)>0$ imply that the probability of stopping before $\tau_n$ can be made arbitrarily small for large $n_P$ by choosing $\beta$ sufficiently small. Define $a_n(u)=\widehat{S}_P(u-)/[S_P(u)\overline{Y}(u)]-1/y(u)$ before stopping and $a_n(u)=0$ afterwards. Using Lemma~2.4 of \citet{Gill1983} in the Aalen-Johansen representation gives, for $t\leq\sigma_\beta$,
\begin{equation*}
\mathcal{R}_{k,n}(t)
=\int_0^tS_P(u)a_n(u)\,\mathrm{d}\overline{M}_k(u)
-\int_0^t\left[\int_0^va_n(u)\,\mathrm{d}\overline{M}(u)\right]\mathrm{d}F_{k,P}(v).
\end{equation*}
Since $\operatorname{Var}[\overline{Y}(u)]\leq y(u)/n_P$, the martingale representation gives
\begin{equation*}
\mathsf{E}[\overline{Y}(u)a_n(u)^2]\leq\frac{C_\beta}{n_PS_P(u)^2}.
\end{equation*}
Combining this bound with $\int_0^{\tau_n}S_P(u)^{-1}\,\mathrm{d}F_{k,P}(u)\leq\log(n_P)$, Doob's inequality and Cauchy-Schwarz imply that the first and second terms are $O_p(n_P^{-1}\sqrt{\log(n_P)})$ and $O_p(n_P^{-1}\log(n_P))$, respectively, uniformly over $t\leq\tau_n$.
Beyond $\tau_n$, the true and estimated CIF increments, as well as the event and centering terms in \eqref{eq:cr-AJ-integral-IF}, are $O_p[S_P(\tau_n)]$. By Fubini's theorem and martingale isometry, the expected supremum of the remaining censoring term over this tail is at most
$Cn_P^{-1/2}\int_{\tau_n}^{\tau}S_P(v)^{-1/2}\,\mathrm{d}F_{k,P}(v)\leq C[S_P(\tau_n)/n_P]^{1/2}$.
These bounds give $\sup_{t\in[0, \tau]}|\mathcal{R}_{k,n}(t)|=O_p(n_P^{-1}\log(n_P))$ and hence the result. \qed

\begin{lemma}\label{lem:cr-plugin}
Under the conditions of Theorem~\ref{th:cr-consistency-rate}, let $\gamma_n=(\log(n_0))^3/n_0$. On $\mathcal{E}_n$, there exist processes $Z_n$ and $R_n$ such that, for $\boldsymbol{\vartheta}\in\Theta_{K,n}$,
\begin{equation*}
\mathbb{P}_{n_P}[m_{\boldsymbol{\vartheta}}(\widehat{\boldsymbol{F}}_P,\widehat{Q}_{\boldsymbol{Z}})
-m_{\boldsymbol{\vartheta}_{0n}}(\widehat{\boldsymbol{F}}_P,\widehat{Q}_{\boldsymbol{Z}})]
-\mathsf{P}_O[m_{\boldsymbol{\vartheta}}-m_{\boldsymbol{\vartheta}_{0n}}]=Z_n(\boldsymbol{\vartheta})+R_n(\boldsymbol{\vartheta}).
\end{equation*}
For $CM_n^{-s}\leq\delta\leq\delta_0$ with fixed $\delta_0>0$, these processes satisfy
\begin{equation*}
\begin{aligned}
\mathsf{E}\sup_{\substack{\boldsymbol{\vartheta}\in\Theta_{K,n}\\
d_K(\boldsymbol{\vartheta},\boldsymbol{\vartheta}_0)\leq\delta}}
|Z_n(\boldsymbol{\vartheta})|
&\leq C\left[\sqrt{\frac{M_n\log(n_0)}{n_0}}(\delta+M_n^{-s})+\frac{M_n\log(n_0)}{n_0}\right],\\
\sup_{\boldsymbol{\vartheta}\in\Theta_{K,n}}|R_n(\boldsymbol{\vartheta})|
&=O_p(\gamma_n).
\end{aligned}
\end{equation*}
Consequently,
\begin{equation}\label{eq:cr-local-modulus}
\begin{aligned}
&\sup_{\substack{\boldsymbol{\vartheta}\in\Theta_{K,n}\\d_K(\boldsymbol{\vartheta},\boldsymbol{\vartheta}_0)\leq\delta}}
\Bigl|\mathbb{P}_{n_P}[m_{\boldsymbol{\vartheta}}(\widehat{\boldsymbol{F}}_P,\widehat{Q}_{\boldsymbol{Z}})-m_{\boldsymbol{\vartheta}_{0n}}(\widehat{\boldsymbol{F}}_P,\widehat{Q}_{\boldsymbol{Z}})]-\mathsf{P}_O[m_{\boldsymbol{\vartheta}}-m_{\boldsymbol{\vartheta}_{0n}}]\Bigr|\\
&\qquad=O_p[\sqrt{M_n\log(n_0)/n_0}(\delta+M_n^{-s})+M_n\log(n_0)/n_0].
\end{aligned}
\end{equation}
\end{lemma}

\noindent\textbf{Proof of Lemma~\ref{lem:cr-plugin}.}
Differentiating the log-likelihood at $(\boldsymbol{F}_P,Q_{\boldsymbol{Z}})$ along signed perturbations $\boldsymbol{\nu}_P=(\nu_{P,1},\ldots,\nu_{P,K})$ and $\nu_Q$ gives
\begin{equation*}
\begin{aligned}
\dot{m}_{\boldsymbol{\vartheta},P}[\boldsymbol{\nu}_P]
&=\frac{\mathbbm{1}(D=0)}{A(X,\boldsymbol{Z})}\sum_k\int_{(X,\tau]}R_k(t,\boldsymbol{Z})\,\mathrm{d}\nu_{P,k}(t),\\
\dot{m}_{\boldsymbol{\vartheta},Q}[\nu_Q]
&=-\mathbbm{1}(D>0)\left[\int R_D(X,\boldsymbol{z})\,\mathrm{d}\nu_Q(\boldsymbol{z})\right]\\
&\quad-\frac{\mathbbm{1}(D=0)}{A(X,\boldsymbol{Z})}\sum_k\int_{(X,\tau]}R_k(t,\boldsymbol{Z})
\left[\int R_k(t,\boldsymbol{z})\,\mathrm{d}\nu_Q(\boldsymbol{z})\right]\,\mathrm{d}F_{k,P}(t).
\end{aligned}
\end{equation*}
Let $\boldsymbol{\delta}_{k,t}$ have $\delta_t$ as its $k$th component and zero elsewhere. Integrating against the censored observation density leaves the bounded ratio $A_0/A$, so Cauchy-Schwarz, $F_{k,P}((x,\tau])\leq S_P(x)$, and {\it C3} give
\begin{equation*}
\begin{aligned}
&\sum_k\|\mathsf{P}_O(\dot{m}_{\boldsymbol{\vartheta},P}-\dot{m}_{\boldsymbol{\vartheta}_{0n},P})[\boldsymbol{\delta}_{k,t}]\|_{L_2(F_{k,P})}
+\|\mathsf{P}_O(\dot{m}_{\boldsymbol{\vartheta},Q}-\dot{m}_{\boldsymbol{\vartheta}_{0n},Q})[\delta_{\boldsymbol{z}}-Q_{\boldsymbol{Z}}]\|_{L_2(Q_{\boldsymbol{Z}})}\\
&\qquad\leq Cd_K(\boldsymbol{\vartheta},\boldsymbol{\vartheta}_{0n})\leq C(\delta+M_n^{-s}).
\end{aligned}
\end{equation*}
The population derivative integrands are Lipschitz in the functions $\Lambda_{k,n}=\exp(H_{k,n})$ under the supremum norm and in the regression coefficients, so the construction for \eqref{eq:cr-bracketing-integral} applies. Integrating the source derivative over $\mathsf{P}_O$ gives an integrand of the form
\begin{equation*}
\int R_k(t,\boldsymbol{z})
\left[\int_{x<t}\frac{A_0(x,\boldsymbol{z})}{A(x,\boldsymbol{z})}\,\mathrm{d}P_C(x)\right]
\mathrm{d}Q_{\boldsymbol{Z}}(\boldsymbol{z}).
\end{equation*}
The bounded, nondecreasing inner integral and the uniformly bounded variation of $R_k$ allow application of Lemma~\ref{lem:cr-AJ-uniform}.

Taylor expansion in the distribution arguments, as in \citet{Zong2026}, gives
\begin{equation*}
\begin{aligned}
&\mathbb{P}_{n_P}[m_{\boldsymbol{\vartheta}}(\widehat{\boldsymbol{F}}_P,\widehat{Q}_{\boldsymbol{Z}})-m_{\boldsymbol{\vartheta}}(\boldsymbol{F}_P,Q_{\boldsymbol{Z}})]\\
&\quad={}\mathsf{P}_O\dot{m}_{\boldsymbol{\vartheta},P}[\widehat{\boldsymbol{F}}_P-\boldsymbol{F}_P]
+\mathsf{P}_O\dot{m}_{\boldsymbol{\vartheta},Q}[\widehat{Q}_{\boldsymbol{Z}}-Q_{\boldsymbol{Z}}]\\
&+(\mathbb{P}_{n_P}-\mathsf{P}_O)\{\dot{m}_{\boldsymbol{\vartheta},P}[\widehat{\boldsymbol{F}}_P-\boldsymbol{F}_P]
+\dot{m}_{\boldsymbol{\vartheta},Q}[\widehat{Q}_{\boldsymbol{Z}}-Q_{\boldsymbol{Z}}]\}
+\operatorname{Rem}_{\boldsymbol{\vartheta},n}.
\end{aligned}
\end{equation*}
By Lemma~\ref{lem:cr-AJ-uniform}, each population source derivative equals an influence-function average up to a uniform $O_p(n_P^{-1}\log(n_P))$ error, included in $R_n$ since $n_P^{-1}\log(n_P)=o(\gamma_n)$. The bounds for $\mathcal{K}_{k,\phi}$ transfer the local $L_2$ and bracketing bounds to the influence-function class. The linear source and target terms therefore have expected local supremum at most $C[\sqrt{M_n\log(n_0)/n_0}(\delta+M_n^{-s})+M_n\log(n_0)/n_0]$.

For the empirical cross terms, Lemma~\ref{lem:cr-AJ-uniform} applies to the tail integrands by their uniformly bounded variation. Using $A_0\leq CS_P$ in the censored density, the resulting error is bounded by $O_p(n_P^{-1}\log(n_P))(\mathbb{P}_{n_P}+\mathsf{P}_O)[\mathbbm{1}(D=0)/S_P(X)]=O_p(n_P^{-1}\log(n_P))$.

The remaining terms are averages of kernels centered in both arguments. For bounded integrands, $\mathsf{E}[\mathcal{K}_{k,\phi\mathbbm{1}(\cdot>x)}(O)^2]\leq CS_P(x)$ and $\int[A_0(x,\boldsymbol{z})S_P(x)/A(x,\boldsymbol{z})^2]\,\mathrm{d}P_C(x)\,\mathrm{d}Q_{\boldsymbol{Z}}(\boldsymbol{z})\leq C$.
These bounds also apply to the absolute jump and compensator terms, giving a square-integrable envelope $F$ for the source kernels. The target kernels are bounded. For either kernel class $\mathcal{K}_{K,n}$, the construction for \eqref{eq:cr-bracketing-integral} gives $\sup_W\log N(\epsilon\|F\|_{L_2(W)},\mathcal{K}_{K,n},L_2(W))\leq CM_n\log(CL_n/\epsilon)$.

Following the calculations in \citet{Sherman1994} and using this entropy bound with $\log (L_n)=a\log(n_0)$, we obtain
\begin{equation*}
\begin{aligned}
\mathsf{E}\sup_{f\in\mathcal{K}_{K,n}}\left|\frac{1}{n_Pn_Q}\sum_{i,j}f(O_i,\boldsymbol{Z}_j^Q)\right|&\leq\frac{CM_n\log(n_0)}{\sqrt{n_Pn_Q}},\\
\mathsf{E}\sup_{f\in\mathcal{K}_{K,n}}\left|\frac{1}{n_P^2}\sum_{i\neq j}f(O_i,O_j)\right|&\leq\frac{CM_n\log(n_0)}{n_P}.
\end{aligned}
\end{equation*}
For censored observations, the source diagonal term is $-1+\int_0^X y(u)^{-1}\,\mathrm{d}M_C(u)$, which does not depend on $\boldsymbol{\vartheta}$ and cancels in the contrast. After centering, its contribution to the contrast is uniformly $O(n_P^{-1})$. Since both population and empirical tail-integral ratios at two parameter values are bounded above and away from zero on $\mathcal{E}_n$, the remainder after linearizing their log contrast is bounded by the sum of their squared relative errors.

For the nonlinear source remainder, set $N=n_P$ and $L_N=\log N$. The event, censoring jump, and compensator components of \eqref{eq:cr-AJ-integral-IF} with $\phi=\mathbbm{1}(\cdot>t)$ are bounded monotone functions of $t$, with tail second moments bounded by $CS_P(x)$ for $t\geq x$. Bernstein's inequality on a grid with source probability increments at most $N^{-2}$, followed by monotone interpolation, gives $\sup_{t\geq x}|\mathbb{P}_N\mathcal{K}_{k,\mathbbm{1}(\cdot>t)}|\leq O_p(1)[\sqrt{S_P(x)L_N/N}+L_N/N]$ uniformly in $x$ and $k$. Lemma~\ref{lem:cr-AJ-uniform} and integration by parts then give
\begin{equation*}
\sup_{\boldsymbol{\vartheta},\boldsymbol{z}}
|A_{\boldsymbol{\vartheta}}(x,\boldsymbol{z};\widehat{\boldsymbol{F}}_P,Q_{\boldsymbol{Z}})
-A_{\boldsymbol{\vartheta}}(x,\boldsymbol{z})|
\leq O_p(1)\left[\sqrt{\frac{S_P(x)L_N}{N}}+\frac{L_N}{N}\right].
\end{equation*}
Let $e_{\boldsymbol{\vartheta}}$ be this signed difference divided by $A_{\boldsymbol{\vartheta}}$. Since $A_{\boldsymbol{\vartheta}}\geq cS_P$, its square is uniformly bounded by $O_p(1)[L_N/(NS_P)+L_N^2/(N^2S_P^2)]$.

For $q_N=(NL_N)^{-1}$, the censored observation density gives $\mathsf{P}\{\exists i,\ D_i=0,\ S_P(X_i)<q_N\}\leq CNq_N=o(1)$. Moreover, $\mathsf{P}_O[\mathbbm{1}(D=0)/S_P(X)]\leq C$ and $\mathsf{P}_O[\mathbbm{1}(D=0)\mathbbm{1}(S_P(X)\geq q_N)/S_P(X)^2]\leq C/q_N$. Markov's inequality therefore yields
\begin{equation*}
\mathbb{P}_N\left[\mathbbm{1}(D=0)\sup_{\boldsymbol{\vartheta}}e_{\boldsymbol{\vartheta}}(X,\boldsymbol{Z})^2\right]
=O_p\left(\frac{L_N}{N}+\frac{L_N^2}{N^2q_N}\right)
=O_p(L_N^3/N).
\end{equation*}
Together with the preceding log-contrast inequality, this bounds the nonlinear source remainder uniformly by $O_p(L_N^3/N)$.

For the target distribution, {\it C3} gives uniform empirical process bounds of order $O_p(n_Q^{-1/2})$ for $\tilde{h}_k(v,\boldsymbol{\beta}_k,\boldsymbol{z})$ and $\partial_v\tilde{h}_k(v,\boldsymbol{\beta}_k,\boldsymbol{z})$ on $v\in[0,\exp(M)]$. The boundedness and monotonicity of $\Lambda_k=\exp(H_k)$ give the same order for the supremum norm and total variation of the first-order perturbation of $R_k$. Its second-order remainder is $O_p(n_Q^{-1})$ in both norms. At fixed $\widehat{\boldsymbol{F}}_P$, the censored integral and its derivatives share the same empirical tail-mass factor, giving a log-likelihood remainder of order $O_p(n_Q^{-1})$. The preceding relative squared-error bound and Cauchy-Schwarz give $O_p[L_N^{3/2}/\sqrt{n_Pn_Q}]$ for the mixed source-target term. Thus the nonlinear remainder is uniformly $O_p(\gamma_n)$, since $(\log(n_P))^3/n_P+1/n_Q=O(\gamma_n)$.

Combining this expansion with the bound for $(\mathbb{P}_{n_P}-\mathsf{P}_O)(m_{\boldsymbol{\vartheta}}-m_{\boldsymbol{\vartheta}_{0n}})$ gives the stated decomposition on $\mathcal{E}_n$, with $Z_n$ containing the linear empirical and centered cross terms and $R_n$ the remaining terms. Their bounds follow from the calculations above. 
For $\delta\geq CM_n^{-s}$, $\gamma_n=o[\sqrt{M_n\log(n_0)/n_0}(\delta+M_n^{-s})+M_n\log(n_0)/n_0]$. Markov's inequality then gives \eqref{eq:cr-local-modulus}. \qed

\section{Variance Estimation}\label{app:variance}

Let $\widehat{P}_O=n_P^{-1}\sum_{i=1}^{n_P}\delta_{O_i}$ denote the source empirical distribution, where $\delta_{O_i}$ is the unit point mass at $O_i$.  
The spline basis is fixed, and all quantities are evaluated at $\widehat{\boldsymbol{\theta}}$ unless otherwise stated.

We hold the Aalen-Johansen estimators and the target empirical distribution fixed when differentiating \eqref{eq:cr-working-loglik} with respect to $\boldsymbol{\theta}$. The derivative of the event contribution $\log\widehat{R}_k(t,\boldsymbol{z})$ is
\begin{equation*}
\boldsymbol{e}_k(t,\boldsymbol{z})
=\frac{\partial\log\widehat{R}_k(t,\boldsymbol{z})}{\partial\boldsymbol{\theta}}=\frac{h_k'(\eta_k(t,\boldsymbol{z}))}{h_k(\eta_k(t,\boldsymbol{z}))}\boldsymbol{d}_k(t,\boldsymbol{z})
-\frac{\sum_{j=1}^{n_Q}h_k'(\eta_k(t,\boldsymbol{Z}_j^Q))\boldsymbol{d}_k(t,\boldsymbol{Z}_j^Q)}{n_Q\widehat{D}_k(t)},
\end{equation*}
where $\widehat{D}_k(t)=n_Q^{-1}\sum_{j=1}^{n_Q}h_k(\eta_k(t,\boldsymbol{Z}_j^Q))$, $\widehat{R}_k(t,\boldsymbol{z})=h_k(\eta_k(t,\boldsymbol{z}))/\widehat{D}_k(t)$, and $\boldsymbol{d}_k(t,\boldsymbol{z})=\partial\eta_k(t,\boldsymbol{z})/\partial\boldsymbol{\theta}$. The cause-$k$ part of $\boldsymbol{d}_k(t,\boldsymbol{z})$ is $(\boldsymbol{z}^\top,B_{k1}(t),\ldots,B_{km_k}(t))^\top$, and all other entries are zero.

Differentiating the individual log-likelihood contribution $\ell_i$ with respect to $\boldsymbol{\theta}$ gives
\begin{equation*}
\boldsymbol{s}_i
=\frac{\partial\ell_i}{\partial\boldsymbol{\theta}}
=\begin{cases}
\boldsymbol{e}_{D_i}(X_i,\boldsymbol{Z}_i),&D_i>0,\\[4pt]
\displaystyle\frac{\sum_{k=1}^K\sum_{l:U_l>X_i}W_{kl}\widehat{R}_k(U_l,\boldsymbol{Z}_i)\boldsymbol{e}_k(U_l,\boldsymbol{Z}_i)}{A_i},&D_i=0,
\end{cases}
\end{equation*}
where $A_i=\sum_{k=1}^K\sum_{l:U_l>X_i}W_{kl}\widehat{R}_k(U_l,\boldsymbol{Z}_i)$. The average score is $\widehat{\boldsymbol{U}}=n_P^{-1}\sum_{i=1}^{n_P}\boldsymbol{s}_i$.

For source observation $i$, consider $\widehat{P}_{O,\epsilon,i}=(1-\epsilon)\widehat{P}_O+\epsilon\delta_{O_i}$. Differentiating the cause-$k$ hazard increment $N_{kl}/Y_l$ with respect to $\epsilon$ at zero gives
\begin{equation*}
\delta_{ikl}
=\frac{n_P}{Y_l}\left[\mathbbm{1}(X_i=U_l,D_i=k)-\frac{N_{kl}}{Y_l}\mathbbm{1}(X_i\geq U_l)\right].
\end{equation*}
Differentiating $\widehat{S}_P(U_l)$ and $W_{kl}$ with respect to $\epsilon$ at zero gives
\begin{equation}\label{eq:variance-mass-recursion}
\begin{aligned}
K_{il}&=\left.\frac{\mathrm{d}\widehat{S}_P(U_l)}{\mathrm{d}\epsilon}\right|_{\epsilon=0}=\left(1-\frac{N_l}{Y_l}\right)K_{i,l-1}-\widehat{S}_P(U_l-)\sum_{k=1}^K\delta_{ikl},\\
\alpha_{i,kl}&=\left.\frac{\mathrm{d}W_{kl}}{\mathrm{d}\epsilon}\right|_{\epsilon=0}=\frac{N_{kl}}{Y_l}K_{i,l-1}+\widehat{S}_P(U_l-)\delta_{ikl},
\end{aligned}
\end{equation}
where $K_{i0}=0$.

Using \eqref{eq:variance-mass-recursion}, we differentiate the average score under $\widehat{P}_{O,\epsilon,i}$ with $\boldsymbol{\theta}$ and $\widehat{Q}_{\boldsymbol{Z}}$ held fixed. This gives the estimated source influence function
\begin{equation*}
\begin{aligned}
\widehat{\boldsymbol{\xi}}_{P,i}
={}&\left.\frac{\mathrm{d}\widehat{\boldsymbol{U}}(\boldsymbol{\theta};\widehat{P}_{O,\epsilon,i},\widehat{Q}_{\boldsymbol{Z}})}{\mathrm{d}\epsilon}\right|_{\epsilon=0}\\
={}&\boldsymbol{s}_i-\widehat{\boldsymbol{U}}+\frac{1}{n_P}\sum_{r:D_r=0}\frac{1}{A_r}
\sum_{k=1}^K\sum_{l:U_l>X_r}\alpha_{i,kl}\widehat{R}_k(U_l,\boldsymbol{Z}_r)[\boldsymbol{e}_k(U_l,\boldsymbol{Z}_r)-\boldsymbol{s}_r].
\end{aligned}
\end{equation*}
For target observation $j$, consider $\widehat{Q}_{\epsilon,j}=(1-\epsilon)\widehat{Q}_{\boldsymbol{Z}}+\epsilon\delta_{\boldsymbol{Z}_j^Q}$. Differentiating the average score with respect to $\epsilon$ at zero, with $\boldsymbol{\theta}$ and $\widehat{P}_O$ held fixed, gives the estimated target influence function
\begin{equation*}
\begin{aligned}
\widehat{\boldsymbol{\xi}}_{Q,j}
={}&\left.\frac{\mathrm{d}\widehat{\boldsymbol{U}}(\boldsymbol{\theta};\widehat{P}_O,\widehat{Q}_{\epsilon,j})}{\mathrm{d}\epsilon}\right|_{\epsilon=0}\\
={}&-\frac{1}{n_P}\bigg\{
\sum_{i:D_i>0}\widehat{R}_{D_i}(X_i,\boldsymbol{Z}_j^Q)\boldsymbol{e}_{D_i}(X_i,\boldsymbol{Z}_j^Q)\\
&\qquad+\sum_{i:D_i=0}\frac{1}{A_i}\sum_{k=1}^K\sum_{l:U_l>X_i}
 W_{kl}\widehat{R}_k(U_l,\boldsymbol{Z}_i)\widehat{R}_k(U_l,\boldsymbol{Z}_j^Q)\\
&\qquad\times[\boldsymbol{e}_k(U_l,\boldsymbol{Z}_i)-\boldsymbol{s}_i+\boldsymbol{e}_k(U_l,\boldsymbol{Z}_j^Q)]
\bigg\}.
\end{aligned}
\end{equation*}
The estimated influence functions satisfy $n_P^{-1}\sum_i\widehat{\boldsymbol{\xi}}_{P,i}=n_Q^{-1}\sum_j\widehat{\boldsymbol{\xi}}_{Q,j}=\boldsymbol{0}$. Their empirical covariance matrices are $\widehat{\Omega}_P=n_P^{-1}\sum_{i=1}^{n_P}\widehat{\boldsymbol{\xi}}_{P,i}\widehat{\boldsymbol{\xi}}_{P,i}^\top$ and $\widehat{\Omega}_Q=n_Q^{-1}\sum_{j=1}^{n_Q}\widehat{\boldsymbol{\xi}}_{Q,j}\widehat{\boldsymbol{\xi}}_{Q,j}^\top$.
Substituting $\widehat{J}=n_P^{-1}\sum_i\boldsymbol{s}_i\boldsymbol{s}_i^\top$, $\widehat{\Omega}_P$, and $\widehat{\Omega}_Q$ into the covariance formula in Section~\ref{sec:cr-asymptotic} yields $\widehat{V}_{\boldsymbol{\beta}}$.
\section{Additional Results}\label{app:add-results}

\subsection{Additional simulation results}\label{app:simulation}

\begin{table}[H]
\centering
\caption{Estimation results of the regression parameters for $(n_P,n_Q)=(600,400)$ and source censoring percentage of $20\%$.}
\label{tab:estimation-600-400-20}
\resizebox{\textwidth}{!}{%
\begin{tabular}{@{}ccccccccccccc@{}}
\toprule
\multirow{2}{*}{Link} & \multirow{2}{*}{Cause} & \multicolumn{5}{c}{$\beta_{k1}$} &  & \multicolumn{5}{c}{$\beta_{k2}$} \\ \cmidrule(lr){3-7} \cmidrule(l){9-13} 
 &  & Bias & MSE & ESD & ASE & CP &  & Bias & MSE & ESD & ASE & CP \\ \midrule
PH/PH & 1 & 0.0322 & 0.0184 & 0.1320 & 0.1440 & 0.960 &  & -0.0518 & 0.0196 & 0.1300 & 0.1491 & 0.957 \\
 & 2 & 0.0263 & 0.0180 & 0.1317 & 0.1429 & 0.962 &  & 0.0496 & 0.0185 & 0.1267 & 0.1493 & 0.968 \\
PO/PO & 1 & 0.0247 & 0.0244 & 0.1542 & 0.1688 & 0.963 &  & -0.0383 & 0.0229 & 0.1465 & 0.1732 & 0.975 \\
 & 2 & 0.0216 & 0.0255 & 0.1582 & 0.1681 & 0.959 &  & 0.0391 & 0.0251 & 0.1536 & 0.1728 & 0.955 \\
PO/PH & 1 & 0.0289 & 0.0257 & 0.1579 & 0.1667 & 0.948 &  & -0.0575 & 0.0291 & 0.1606 & 0.1703 & 0.946 \\
 & 2 & 0.0175 & 0.0155 & 0.1232 & 0.1454 & 0.978 &  & 0.0268 & 0.0169 & 0.1273 & 0.1509 & 0.964 \\ \bottomrule
\end{tabular}%
}
\end{table}

\begin{table}[H]
\centering
\caption{Estimation results of the regression parameters for $(n_P,n_Q)=(1200,800)$ and source censoring percentage of $20\%$.}
\label{tab:estimation-1200-800-20}
\resizebox{\textwidth}{!}{%
\begin{tabular}{@{}ccccccccccccc@{}}
\toprule
\multirow{2}{*}{Link} & \multirow{2}{*}{Cause} & \multicolumn{5}{c}{$\beta_{k1}$} &  & \multicolumn{5}{c}{$\beta_{k2}$} \\ \cmidrule(lr){3-7} \cmidrule(l){9-13} 
 &  & Bias & MSE & ESD & ASE & CP &  & Bias & MSE & ESD & ASE & CP \\ \midrule
PH/PH & 1 & 0.0177 & 0.0097 & 0.0969 & 0.1020 & 0.955 &  & -0.0366 & 0.0107 & 0.0968 & 0.1065 & 0.954 \\
 & 2 & 0.0194 & 0.0099 & 0.0977 & 0.1020 & 0.953 &  & 0.0338 & 0.0113 & 0.1006 & 0.1062 & 0.956 \\
PO/PO & 1 & 0.0150 & 0.0140 & 0.1175 & 0.1199 & 0.947 &  & -0.0265 & 0.0124 & 0.1082 & 0.1234 & 0.964 \\
 & 2 & 0.0155 & 0.0125 & 0.1106 & 0.1198 & 0.968 &  & 0.0315 & 0.0124 & 0.1067 & 0.1234 & 0.960 \\
PO/PH & 1 & 0.0209 & 0.0141 & 0.1170 & 0.1184 & 0.938 &  & -0.0438 & 0.0148 & 0.1136 & 0.1214 & 0.944 \\
 & 2 & 0.0105 & 0.0084 & 0.0912 & 0.1027 & 0.966 &  & 0.0173 & 0.0087 & 0.0918 & 0.1069 & 0.964 \\ \bottomrule
\end{tabular}%
}
\end{table}

\begin{table}[H]
\centering
\caption{Prediction performance for $(n_P,n_Q)=(600,400)$ and source censoring percentage of $20\%$.}
\label{tab:prediction-600-400-20}
\resizebox{0.85\textwidth}{!}{%
\begin{tabular}{@{}cccccccccc@{}}
\toprule
\multirow{2}{*}{Method} & \multirow{2}{*}{Cause} & \multicolumn{2}{c}{PH/PH} &  & \multicolumn{2}{c}{PO/PO} &  & \multicolumn{2}{c}{PO/PH} \\ \cmidrule(lr){3-4} \cmidrule(lr){6-7} \cmidrule(l){9-10}
 &  & IBS & C-index &  & IBS & C-index &  & IBS & C-index \\ \midrule
CIF-Reg & 1 & 0.2260 & 0.7074 &  & 0.2140 & 0.6894 &  & 0.2297 & 0.6712 \\
 & 2 & 0.2269 & 0.7060 &  & 0.2158 & 0.6884 &  & 0.2031 & 0.7264 \\
TransCR & 1 & 0.2131 & 0.6974 &  & 0.2238 & 0.6670 &  & 0.2275 & 0.6642 \\
 & 2 & 0.2139 & 0.6965 &  & 0.2256 & 0.6661 &  & 0.2109 & 0.6989 \\
RSF & 1 & 0.2381 & 0.6863 &  & 0.2312 & 0.6435 &  & 0.2497 & 0.6328 \\
 & 2 & 0.2409 & 0.6838 &  & 0.2351 & 0.6406 &  & 0.2177 & 0.6966 \\
Zong-LS & 1 & 0.2674 & 0.6555 &  & 0.2591 & 0.6220 &  & 0.3739 & 0.6227 \\
 & 2 & 0.2705 & 0.6488 &  & 0.2609 & 0.6176 &  & 0.3061 & 0.5700 \\
Proposed & 1 & 0.1459 & 0.7704 &  & 0.1805 & 0.7318 &  & 0.1873 & 0.7313 \\
 & 2 & 0.1457 & 0.7701 &  & 0.1813 & 0.7314 &  & 0.1422 & 0.7700 \\ \bottomrule
\end{tabular}%
}
\end{table}

\begin{table}[H]
\centering
\caption{Prediction performance for $(n_P,n_Q)=(1200,800)$ and source censoring percentage of $20\%$.}
\label{tab:prediction-1200-800-20}
\resizebox{0.85\textwidth}{!}{%
\begin{tabular}{@{}cccccccccc@{}}
\toprule
\multirow{2}{*}{Method} & \multirow{2}{*}{Cause} & \multicolumn{2}{c}{PH/PH} &  & \multicolumn{2}{c}{PO/PO} &  & \multicolumn{2}{c}{PO/PH} \\ \cmidrule(lr){3-4} \cmidrule(lr){6-7} \cmidrule(l){9-10}
 &  & IBS & C-index &  & IBS & C-index &  & IBS & C-index \\ \midrule
CIF-Reg & 1 & 0.2263 & 0.7062 &  & 0.2154 & 0.6898 &  & 0.2300 & 0.6715 \\
 & 2 & 0.2264 & 0.7069 &  & 0.2139 & 0.6896 &  & 0.2021 & 0.7273 \\
TransCR & 1 & 0.2133 & 0.6961 &  & 0.2254 & 0.6663 &  & 0.2281 & 0.6635 \\
 & 2 & 0.2138 & 0.6960 &  & 0.2238 & 0.6664 &  & 0.2107 & 0.6978 \\
RSF & 1 & 0.2401 & 0.6830 &  & 0.2365 & 0.6398 &  & 0.2555 & 0.6268 \\
 & 2 & 0.2423 & 0.6825 &  & 0.2349 & 0.6386 &  & 0.2164 & 0.6969 \\
Zong-LS & 1 & 0.2202 & 0.6722 &  & 0.2275 & 0.6391 &  & 0.3515 & 0.6419 \\
 & 2 & 0.2174 & 0.6806 &  & 0.2273 & 0.6373 &  & 0.3098 & 0.5382 \\
Proposed & 1 & 0.1418 & 0.7705 &  & 0.1783 & 0.7319 &  & 0.1815 & 0.7321 \\
 & 2 & 0.1417 & 0.7704 &  & 0.1774 & 0.7321 &  & 0.1392 & 0.7705 \\ \bottomrule
\end{tabular}%
}
\end{table}

\subsection{Additional Results for the SEER Analysis}\label{app:real-data}

\begin{table}[H]
\centering
\caption{Conditional independence test $p$-values in the SEER breast cancer analysis.}
\label{tab:real-conditional-tests}
\begin{tabular}{lrr}
\toprule
Covariate & Breast cancer death & Other-cause death \\
\midrule
Age & 0.14 & 0.04 \\
Tumor size & 0.12 & 0.35 \\
Positive nodes & 0.34 & 0.78 \\
Grade & 0.75 & 0.50 \\
ER & 0.55 & 0.31 \\
\bottomrule
\end{tabular}
\end{table}

\begin{table}[H]
\centering
\caption{Target prediction for all link combinations in the SEER breast cancer analysis.}
\label{tab:real-all-links}
\small
\begin{tabular}{ccccccc}
\toprule
\multirow{2}{*}{Method} & \multirow{2}{*}{Link} & \multicolumn{2}{c}{Breast cancer death} & \multicolumn{2}{c}{Other-cause death} & \multirow{2}{*}{Mean IBS} \\ \cmidrule(lr){3-4} \cmidrule(lr){5-6}
 &  & IBS & C-index & IBS & C-index &  \\ \midrule
CIF-Reg & PH/PH & 0.05224 & 0.6492 & 0.07843 & 0.6444 & 0.06534 \\
CIF-Reg & PH/PO & 0.05224 & 0.6492 & 0.07699 & 0.6568 & 0.06462 \\
CIF-Reg & PO/PH & 0.05203 & 0.6564 & 0.07843 & 0.6444 & 0.06523 \\
CIF-Reg & PO/PO & 0.05203 & 0.6564 & 0.07700 & 0.6568 & 0.06452 \\
TransCR & PH/PH & 0.05316 & 0.5853 & 0.08061 & 0.6180 & 0.06688 \\
TransCR & PH/PO & 0.05470 & 0.5385 & 0.07844 & 0.6367 & 0.06657 \\
TransCR & PO/PH & 0.05308 & 0.6005 & 0.08100 & 0.6017 & 0.06704 \\
TransCR & PO/PO & 0.05483 & 0.5450 & 0.07902 & 0.6284 & 0.06692 \\
Proposed & PH/PH & 0.05513 & 0.6909 & 0.07249 & 0.6808 & 0.06381 \\
Proposed & PH/PO & 0.05006 & 0.6914 & 0.07285 & 0.6795 & 0.06146 \\
Proposed & PO/PH & 0.05514 & 0.6899 & 0.07300 & 0.6808 & 0.06407 \\
Proposed & PO/PO & 0.04937 & 0.6915 & 0.07653 & 0.6785 & 0.06295 \\
\bottomrule
\end{tabular}
\end{table}

\section{Sensitivity Analyses}\label{app:sensitivity}

We evaluate the performance of the proposed method under departures from independent source censoring and the label shift assumption \eqref{eq:cr-label-shift} in the PO/PH simulation setting with $(n_P,n_Q)=(600,400)$. The target distribution and estimation procedure remain the same as in Section~\ref{sec:simulation}, and only the source data generation is modified in three ways. First, for covariate-dependent censoring, $C$ given $\boldsymbol{Z}$ follows an exponential distribution with rate $\lambda_C\exp(\gamma_C(Z_1+Z_2))$, where $\gamma_C\in\{0.3,0.7\}$ and $C\perp(T,J)\mid\boldsymbol{Z}$. Second, for informative censoring, $T$ and $C$ are linked through a Gaussian copula with correlation $\rho_C\in\{0.3,0.7\}$ \citep{czado2023dependent}, where $C$ has an exponential marginal distribution with rate $\lambda_C$. Third, for departures from label shift, we set $p_{\boldsymbol{Z}\mid T,J}(\boldsymbol{z}\mid t,k)=(1-\omega)q_{\boldsymbol{Z}\mid T,J}(\boldsymbol{z}\mid t,k)+\omega q_{\boldsymbol{Z}}(\boldsymbol{z})$ with $\omega\in\{0.05,0.10\}$. In the first two settings, $\lambda_C$ is chosen to yield $20\%$ or $40\%$ source censoring.

Table~\ref{tab:sensitivity} summarizes the estimation and target prediction results. Under covariate-dependent censoring, estimation and coverage remain close to the original setting under mild dependence or lower censoring, with noticeable bias and coverage loss appearing only when both the dependence and the censoring proportion are high. Under informative censoring, the estimates and coverages stay close to the original setting across both censoring levels. Under departures from label shift, $\omega=0.05$ causes only minor changes, while $\omega=0.10$ increases bias and reduces coverage for cause~2. Across all settings, target prediction changes little in terms of both IBS and C-index. Overall, these results indicate that the proposed method continues to perform well under moderate departures from independent censoring and label shift, supporting its use in practice when these assumptions do not hold strictly.

\begin{table}[H]
\centering
\caption{Sensitivity analysis results of the proposed method under the PO/PH links for $(n_P,n_Q)=(600,400)$ and source censoring percentages of $20\%$ and $40\%$.}
\label{tab:sensitivity}
\resizebox{\textwidth}{!}{%
\begin{tabular}{@{}lccccccccccccccc@{}}
\toprule
\multirow{2}{*}{Setting} & \multirow{2}{*}{Cause} & \multicolumn{5}{c}{$\beta_{k1}$} &  & \multicolumn{5}{c}{$\beta_{k2}$} &  & \multicolumn{2}{c}{Prediction} \\ \cmidrule(lr){3-7} \cmidrule(lr){9-13} \cmidrule(l){15-16}
 &  & Bias & MSE & ESD & ASE & CP &  & Bias & MSE & ESD & ASE & CP &  & IBS & C-index \\ \midrule
\multicolumn{16}{@{}c}{20\% source censoring} \\ \midrule
Original          & 1 & 0.0289 & 0.0257 & 0.1579 & 0.1667 & 0.948 &  & -0.0575 & 0.0291 & 0.1606 & 0.1703 & 0.946 &  & 0.1873 & 0.7313 \\
                  & 2 & 0.0175 & 0.0155 & 0.1232 & 0.1454 & 0.978 &  & 0.0268 & 0.0169 & 0.1273 & 0.1509 & 0.964 &  & 0.1422 & 0.7700 \\
$\gamma_C = 0.3$  & 1 & 0.0347 & 0.0258 & 0.1568 & 0.1667 & 0.953 &  & -0.0515 & 0.0280 & 0.1592 & 0.1686 & 0.944 &  & 0.1869 & 0.7313 \\
                  & 2 & 0.0134 & 0.0148 & 0.1210 & 0.1440 & 0.979 &  & 0.0254 & 0.0163 & 0.1253 & 0.1491 & 0.971 &  & 0.1421 & 0.7700 \\
$\gamma_C = 0.7$  & 1 & 0.0488 & 0.0273 & 0.1581 & 0.1663 & 0.953 &  & -0.0453 & 0.0268 & 0.1573 & 0.1663 & 0.951 &  & 0.1858 & 0.7313 \\
                  & 2 & 0.0062 & 0.0142 & 0.1189 & 0.1431 & 0.981 &  & 0.0183 & 0.0156 & 0.1235 & 0.1478 & 0.973 &  & 0.1418 & 0.7700 \\
$\rho_C = 0.3$    & 1 & 0.0324 & 0.0264 & 0.1592 & 0.1672 & 0.951 &  & -0.0533 & 0.0284 & 0.1600 & 0.1703 & 0.945 &  & 0.1872 & 0.7313 \\
                  & 2 & 0.0215 & 0.0164 & 0.1265 & 0.1441 & 0.967 &  & 0.0255 & 0.0159 & 0.1237 & 0.1492 & 0.969 &  & 0.1425 & 0.7700 \\
$\rho_C = 0.7$    & 1 & 0.0330 & 0.0266 & 0.1599 & 0.1679 & 0.952 &  & -0.0425 & 0.0280 & 0.1618 & 0.1697 & 0.944 &  & 0.1875 & 0.7313 \\
                  & 2 & 0.0233 & 0.0165 & 0.1264 & 0.1441 & 0.972 &  & 0.0157 & 0.0160 & 0.1254 & 0.1488 & 0.966 &  & 0.1423 & 0.7700 \\
$\omega = 0.05$   & 1 & -0.0213 & 0.0249 & 0.1565 & 0.1667 & 0.946 &  & -0.0041 & 0.0253 & 0.1592 & 0.1693 & 0.957 &  & 0.1893 & 0.7310 \\
                  & 2 & -0.0457 & 0.0170 & 0.1223 & 0.1398 & 0.946 &  & -0.0381 & 0.0172 & 0.1257 & 0.1437 & 0.938 &  & 0.1439 & 0.7699 \\
$\omega = 0.10$   & 1 & -0.0689 & 0.0287 & 0.1548 & 0.1676 & 0.925 &  & 0.0429 & 0.0281 & 0.1621 & 0.1692 & 0.932 &  & 0.1928 & 0.7308 \\
                  & 2 & -0.1036 & 0.0256 & 0.1221 & 0.1366 & 0.882 &  & -0.0962 & 0.0246 & 0.1239 & 0.1396 & 0.879 &  & 0.1465 & 0.7697 \\ \midrule
\multicolumn{16}{@{}c}{40\% source censoring} \\ \midrule
Original          & 1 & 0.0362 & 0.0300 & 0.1695 & 0.1807 & 0.950 &  & -0.0702 & 0.0319 & 0.1643 & 0.1858 & 0.960 &  & 0.1903 & 0.7310 \\
                  & 2 & 0.0125 & 0.0182 & 0.1345 & 0.1601 & 0.964 &  & 0.0312 & 0.0213 & 0.1426 & 0.1665 & 0.970 &  & 0.1441 & 0.7698 \\
$\gamma_C = 0.3$  & 1 & 0.0626 & 0.0334 & 0.1718 & 0.1798 & 0.940 &  & -0.0362 & 0.0263 & 0.1581 & 0.1792 & 0.972 &  & 0.1918 & 0.7310 \\
                  & 2 & -0.0016 & 0.0166 & 0.1290 & 0.1583 & 0.972 &  & 0.0320 & 0.0195 & 0.1359 & 0.1634 & 0.976 &  & 0.1447 & 0.7698 \\
$\gamma_C = 0.7$  & 1 & 0.1292 & 0.0486 & 0.1788 & 0.1813 & 0.896 &  & -0.0017 & 0.0226 & 0.1504 & 0.1729 & 0.973 &  & 0.1907 & 0.7306 \\
                  & 2 & -0.0300 & 0.0154 & 0.1206 & 0.1574 & 0.965 &  & 0.0051 & 0.0155 & 0.1245 & 0.1601 & 0.979 &  & 0.1433 & 0.7697 \\
$\rho_C = 0.3$    & 1 & 0.0344 & 0.0305 & 0.1714 & 0.1799 & 0.948 &  & -0.0584 & 0.0324 & 0.1703 & 0.1834 & 0.946 &  & 0.1883 & 0.7310 \\
                  & 2 & 0.0193 & 0.0179 & 0.1325 & 0.1587 & 0.976 &  & 0.0285 & 0.0195 & 0.1368 & 0.1641 & 0.970 &  & 0.1437 & 0.7698 \\
$\rho_C = 0.7$    & 1 & 0.0383 & 0.0316 & 0.1736 & 0.1810 & 0.947 &  & -0.0427 & 0.0307 & 0.1701 & 0.1825 & 0.951 &  & 0.1888 & 0.7310 \\
                  & 2 & 0.0205 & 0.0177 & 0.1317 & 0.1580 & 0.975 &  & 0.0121 & 0.0186 & 0.1359 & 0.1623 & 0.974 &  & 0.1440 & 0.7698 \\
$\omega = 0.05$   & 1 & -0.0130 & 0.0289 & 0.1696 & 0.1802 & 0.956 &  & -0.0203 & 0.0275 & 0.1645 & 0.1842 & 0.964 &  & 0.1924 & 0.7308 \\
                  & 2 & -0.0454 & 0.0201 & 0.1343 & 0.1551 & 0.941 &  & -0.0278 & 0.0209 & 0.1418 & 0.1601 & 0.951 &  & 0.1460 & 0.7697 \\
$\omega = 0.10$   & 1 & -0.0617 & 0.0336 & 0.1728 & 0.1809 & 0.941 &  & 0.0323 & 0.0293 & 0.1681 & 0.1836 & 0.954 &  & 0.1950 & 0.7305 \\
                  & 2 & -0.1009 & 0.0277 & 0.1325 & 0.1520 & 0.883 &  & -0.0886 & 0.0267 & 0.1375 & 0.1556 & 0.895 &  & 0.1495 & 0.7695 \\ \bottomrule
\end{tabular}%
}
\end{table}

{\small\bibliography{reference}}

\begin{thebibliography}{}

\bibitem[Aalen and Johansen, 1978]{AalenJohansen1978}
Aalen, O.~O. and Johansen, S. (1978).
\newblock An empirical transition matrix for non-homogeneous markov chains based on censored observations.
\newblock {\em Scandinavian Journal of Statistics}, 5(3):141--150.

\bibitem[Andersen et~al., 1993]{Andersen1993}
Andersen, P.~K., Borgan, {\O}., Gill, R.~D., and Keiding, N. (1993).
\newblock {\em Statistical Models Based on Counting Processes}.
\newblock Springer.

\bibitem[Biganzoli et~al., 2021]{Biganzoli2021}
Biganzoli, L., Battisti, N. M.~L., Wildiers, H., McCartney, A., Colloca, G., Kunkler, I.~H., Cardoso, M.-J., Cheung, K.-L., de~Glas, N.~A., Trimboli, R.~M., Korc-Grodzicki, B., Soto-Perez-de Celis, E., Ponti, A., Tsang, J., Marotti, L., Benn, K., Aapro, M.~S., and Brain, E. G.~C. (2021).
\newblock Updated recommendations regarding the management of older patients with breast cancer: a joint paper from the {European Society of Breast Cancer Specialists (EUSOMA)} and the {International Society of Geriatric Oncology (SIOG)}.
\newblock {\em The Lancet Oncology}, 22(7):e327--e340.

\bibitem[{Caswell-Jin} et~al., 2024]{Caswell2024}
{Caswell-Jin}, J.~L., Sun, L.~P., Munoz, D., Lu, Y., Li, Y., Huang, H., Hampton, J.~M., Song, J., Jayasekera, J., Schechter, C., Alagoz, O., Stout, N.~K., {Trentham-Dietz}, A., Lee, S.~J., Huang, X., Mandelblatt, J.~S., Berry, D.~A., Kurian, A.~W., and Plevritis, S.~K. (2024).
\newblock Analysis of breast cancer mortality in the {US}-1975 to 2019.
\newblock {\em JAMA}, 331(3):233--241.

\bibitem[Czado and Van~Keilegom, 2023]{czado2023dependent}
Czado, C. and Van~Keilegom, I. (2023).
\newblock Dependent censoring based on parametric copulas.
\newblock {\em Biometrika}, 110(3):721--738.

\bibitem[Eriksson et~al., 2015]{Eriksson2015}
Eriksson, F., Li, J., Scheike, T., and Zhang, M.-J. (2015).
\newblock The proportional odds cumulative incidence model for competing risks.
\newblock {\em Biometrics}, 71(3):687--695.

\bibitem[Fine and Gray, 1999]{FineGray1999}
Fine, J.~P. and Gray, R.~J. (1999).
\newblock A proportional hazards model for the subdistribution of a competing risk.
\newblock {\em Journal of the American Statistical Association}, 94(446):496--509.

\bibitem[Geskus, 2024]{Geskus2024}
Geskus, R.~B. (2024).
\newblock Competing risks: Concepts, methods, and software.
\newblock {\em Annual Review of Statistics and Its Application}, 11:227--254.

\bibitem[Gill, 1983]{Gill1983}
Gill, R.~D. (1983).
\newblock Large sample behaviour of the product-limit estimator on the whole line.
\newblock {\em The Annals of Statistics}, 11(1):49--58.

\bibitem[Graf et~al., 1999]{Graf1999}
Graf, E., Schmoor, C., Sauerbrei, W., and Schumacher, M. (1999).
\newblock Assessment and comparison of prognostic classification schemes for survival data.
\newblock {\em Statistics in Medicine}, 18(17--18):2529--2545.

\bibitem[Gray, 1988]{Gray1988}
Gray, R.~J. (1988).
\newblock A class of k-sample tests for comparing the cumulative incidence of a competing risk.
\newblock {\em The Annals of Statistics}, 16(3):1141--1154.

\bibitem[Ishwaran et~al., 2014]{Ishwaran2014}
Ishwaran, H., Gerds, T.~A., Kogalur, U.~B., Moore, R.~D., Gange, S.~J., and Lau, B.~M. (2014).
\newblock Random survival forests for competing risks.
\newblock {\em Biostatistics}, 15(4):757--773.

\bibitem[Kim et~al., 2024]{Kim2024a}
Kim, H., Zhang, X., Zhao, J., and Tian, Q. (2024).
\newblock {ReTaSA}: A nonparametric functional estimation approach for addressing continuous target shift.
\newblock In {\em The Twelfth International Conference on Learning Representations}.

\bibitem[Latouche et~al., 2013]{latouche2013competing}
Latouche, A., Allignol, A., Beyersmann, J., Labopin, M., and Fine, J.~P. (2013).
\newblock A competing risks analysis should report results on all cause-specific hazards and cumulative incidence functions.
\newblock {\em Journal of Clinical Epidemiology}, 66(6):648--653.

\bibitem[Lee et~al., 2025]{LeeMaZhao2025}
Lee, S.-h., Ma, Y., and Zhao, J. (2025).
\newblock Doubly flexible estimation under label shift.
\newblock {\em Journal of the American Statistical Association}, 120(549):278--290.

\bibitem[Li et~al., 2023]{Li2023}
Li, Z., Shen, Y., and Ning, J. (2023).
\newblock Accommodating time-varying heterogeneity in risk estimation under the {Cox} model: A transfer learning approach.
\newblock {\em Journal of the American Statistical Association}, 118(544):2276--2287.

\bibitem[Lin, 1997]{Lin1997}
Lin, D.~Y. (1997).
\newblock Non-parametric inference for cumulative incidence functions in competing risks studies.
\newblock {\em Statistics in Medicine}, 16(8):901--910.

\bibitem[Lipton et~al., 2018]{LiptonWangSmola2018}
Lipton, Z., Wang, Y.-X., and Smola, A. (2018).
\newblock Detecting and correcting for label shift with black box predictors.
\newblock In {\em Proceedings of the 35th International Conference on Machine Learning}, volume~80 of {\em Proceedings of Machine Learning Research}, pages 3122--3130. PMLR.

\bibitem[Lu et~al., 2026]{Lu2026}
Lu, Y., Gu, T., and Duan, R. (2026).
\newblock Adaptive transfer learning for time-to-event modeling with applications in disease risk assessment.
\newblock {\em Biostatistics}, 27(1):kxag011.

\bibitem[Lyche and Schumaker, 1975]{LycheSchumaker1975}
Lyche, T. and Schumaker, L.~L. (1975).
\newblock Local spline approximation methods.
\newblock {\em Journal of Approximation Theory}, 15(4):294--325.

\bibitem[Mao and Lin, 2017]{MaoLin2017}
Mao, L. and Lin, D.~Y. (2017).
\newblock Efficient estimation of semiparametric transformation models for the cumulative incidence of competing risks.
\newblock {\em Journal of the Royal Statistical Society: Series B (Statistical Methodology)}, 79(2):573--587.

\bibitem[Mook et~al., 2011]{Mook2011}
Mook, S., van~'t Veer, L.~J., Rutgers, E.~J., Ravdin, P.~M., van~de Velde, A.~O., van Leeuwen, F.~E., Visser, O., and Schmidt, M.~K. (2011).
\newblock Independent prognostic value of screen detection in invasive breast cancer.
\newblock {\em Journal of the National Cancer Institute}, 103(7):585--597.

\bibitem[Saerens et~al., 2002]{Saerens2002}
Saerens, M., Latinne, P., and Decaestecker, C. (2002).
\newblock Adjusting the outputs of a classifier to new a priori probabilities: A simple procedure.
\newblock {\em Neural Computation}, 14(1):21--41.

\bibitem[Schumaker, 2007]{Schumaker2007}
Schumaker, L.~L. (2007).
\newblock {\em Spline Functions: Basic Theory}.
\newblock Cambridge University Press, 3 edition.

\bibitem[Shen, 1997]{Shen1997}
Shen, X. (1997).
\newblock On methods of sieves and penalization.
\newblock {\em The Annals of Statistics}, 25(6):2555--2591.

\bibitem[Shen and Wong, 1994]{ShenWong1994}
Shen, X. and Wong, W.~H. (1994).
\newblock Convergence rate of sieve estimates.
\newblock {\em The Annals of Statistics}, 22(2):580--615.

\bibitem[Sherman, 1994]{Sherman1994}
Sherman, R.~P. (1994).
\newblock Maximal inequalities for degenerate {U}-processes with applications to optimization estimators.
\newblock {\em The Annals of Statistics}, 22(1):439--459.

\bibitem[Steingrimsson, 2023]{Steingrimsson2023}
Steingrimsson, J.~A. (2023).
\newblock Extending prediction models for use in a new target population with failure time outcomes.
\newblock {\em Biostatistics}, 24(3):728--742.

\bibitem[Tanaka and Scheike, 2026]{tanaka2026estimating}
Tanaka, S. and Scheike, T.~H. (2026).
\newblock Estimating effects on cumulative incidence probabilities by direct polytomous regression and polytomous log-odds product.
\newblock {\em Biometrics}, 82(3):ujag160.

\bibitem[Taylor et~al., 2023]{Taylor2023}
Taylor, C., McGale, P., Probert, J., Broggio, J., Charman, J., Darby, S.~C., Kerr, A.~J., Whelan, T., Cutter, D.~J., Mannu, G., and Dodwell, D. (2023).
\newblock Breast cancer mortality in 500 000 women with early invasive breast cancer diagnosed in england, 1993-2015: Population based observational cohort study.
\newblock {\em BMJ}, 381:e074684.

\bibitem[van~der Vaart and Wellner, 1996]{vanDerVaartWellner1996}
van~der Vaart, A.~W. and Wellner, J.~A. (1996).
\newblock {\em Weak Convergence and Empirical Processes: With Applications to Statistics}.
\newblock Springer, New York.

\bibitem[Wolbers et~al., 2014]{Wolbers2014}
Wolbers, M., Blanche, P., Koller, M.~T., Witteman, J. C.~M., and Gerds, T.~A. (2014).
\newblock Concordance for prognostic models with competing risks.
\newblock {\em Biostatistics}, 15(3):526--539.

\bibitem[Wu et~al., 2026]{wu2026analysis}
Wu, Y., Huang, R., Wang, H.~J., and Xiang, L. (2026).
\newblock Analysis of competing risks data with covariates subject to detection limits.
\newblock {\em Journal of Computational and Graphical Statistics}, 35(1):283--294.

\bibitem[Zeng et~al., 2008]{ZengLinLin2008}
Zeng, D., Lin, D.~Y., and Lin, X. (2008).
\newblock Semiparametric transformation models with random effects for clustered failure time data.
\newblock {\em Statistica Sinica}, 18(1):355--377.

\bibitem[Zhang et~al., 2010]{ZhangHuaHuang2010}
Zhang, Y., Hua, L., and Huang, J. (2010).
\newblock A spline-based semiparametric maximum likelihood estimation method for the {Cox} model with interval-censored data.
\newblock {\em Scandinavian Journal of Statistics}, 37(2):338--354.

\bibitem[Zhou et~al., 2017]{Zhou2017}
Zhou, Q., Hu, T., and Sun, J. (2017).
\newblock A sieve semiparametric maximum likelihood approach for regression analysis of bivariate interval-censored failure time data.
\newblock {\em Journal of the American Statistical Association}, 112(518):664--672.

\bibitem[Zong et~al., 2026]{Zong2026}
Zong, Y., Ma, Y., and Van~Keilegom, I. (2026).
\newblock Survival inference with label-shifted, label-censored source data and unlabeled target data.
\newblock {\em arXiv preprint arXiv:2506.21190}.

\end{thebibliography}

\end{document}